\documentclass[acmsmall, review=false, anonymous=false, natbib=false,authorversion, nonacm, timestamp=false]{acmart} % TODO: Split Bibliography

\usepackage[utf8]{inputenc}
\usepackage{fancyhdr}
\AtBeginDocument{%
    \addtolength{\footskip}{2.0\baselineskip}%
    \fancyfoot[C]{\textit{{Preprint --- do not distribute.}}}%
}

\usepackage{framed}
\usepackage{fancybox}
\usepackage{fontawesome5}
\usepackage{color}
\usepackage{enumitem}
\usepackage{makecell}
\usepackage{multirow}
\usepackage{graphicx}
\usepackage{amsfonts}
\usepackage{booktabs}
\usepackage{algorithm}
\usepackage{algorithmic}
\usepackage{array}
\usepackage{subfig}
\usepackage{textcomp}
\usepackage{url}
\usepackage{verbatim}
\usepackage{tabularx}
\usepackage{calc}
\usepackage{colortbl}

\usepackage{tcolorbox}
\usepackage{listings}
\lstdefinelanguage{searchquery}{
  alsoletter={-},
  morekeywords=[1]{AND, OR, NOT},
  morekeywords=[2]{TITLE-ABS-KEY, PUBYEAR, TITLE, ABSTRACT, KEY},
  sensitive=true,
  morestring=[b]",
  morecomment=[l]{\%},
}
\lstdefinestyle{searchstring}{
  language=searchquery,
  basicstyle=\ttfamily\small,
  backgroundcolor=\color{gray!7},
  frame=single,
  rulecolor=\color{gray!40},
  framesep=6pt,
  xleftmargin=8pt,
  xrightmargin=8pt,
  keepspaces=true,
  showstringspaces=false,
  breaklines=true,
  captionpos=t,
  keywordstyle=[1]\bfseries\color{blue!70!black},   % AND, OR, NOT
  keywordstyle=[2]\bfseries\color{teal},             % field operators
  stringstyle=\color{orange!80!black},               % quoted strings
}
\usepackage{threeparttable}
\usepackage{csquotes}
\usepackage{pgfplots}
\pgfplotsset{compat=1.18}
\usepackage[nopostdot,nonumberlist,acronym]{glossaries}
\definecolor{customblue}{RGB}{70, 130, 180}
\usepackage{tikz}
\usetikzlibrary{arrows.meta, positioning}

\usepackage[
  backend=biber,
  style=acmnumeric,
  citestyle=numeric-comp,
  defernumbers=true,
  sorting=none
]{biblatex}

\newacronym{llm}{LLM}{Large Language Model}
\newacronym{gpt}{GPT}{Generative Pre-trained Transformer}
\newacronym{slr}{SLR}{Systematic Literature Review}
\newacronym{tib}{TIB}{Technische Informationsbibliothek}
\newacronym{doi}{DOI}{Digital Object Identifier}
\newacronym{hitl}{HITL}{Human-in-the-Loop}
\newacronym{ux}{UX}{User Experience}
\newacronym{tam}{TAM}{Technology Acceptance Model}
\newacronym{emm}{EMM}{Estimated Marginal Means}
\newacronym{bleu}{BLEU}{Bilingual Evaluation Understudy}
\newacronym{rouge}{ROUGE}{Recall-Oriented Understudy for Gisting Evaluation}
\newacronym{meteor}{METEOR}{Metric for Evaluation of Translation with Explicit Ordering}
\newacronym{topsis}{TOPSIS}{Technique for Order of Preference by Similarity to Ideal Solution}
\newacronym{lnbip}{LNBIP}{Lecture Notes in Business Information Processing}
\newacronym{lncs}{LNCS}{Lecture Notes in Computer Science}
\newacronym{swebok}{SWEBOK}{Software Engineering Body of Knowledge}
\newacronym{qa}{QA}{Quality Assurance}
\newacronym{se}{SE}{Software Engineering}
\newacronym{nasatlx}{NASA TLX}{NASA Task Load Index}
\newacronym{gqm}{GQM}{Goal Question Metric}

\graphicspath{{./figures/}}

\definecolor{colorbar}{HTML}{9f5a7f}
\definecolor{formalshade}{HTML}{f7f7f7}

\definecolor{tred}{HTML}{ecc8c6}
\definecolor{tyellow}{HTML}{ece5c6}
\definecolor{tlime}{HTML}{d6ecc6}
\definecolor{tgreen}{HTML}{c6ecd1}
\definecolor{tblue}{HTML}{c6eaec}
\definecolor{tdarkblue}{HTML}{c6cdec}
\definecolor{tpurple}{HTML}{dbc6ec}
\definecolor{tpink}{HTML}{ecc6e0}

\AtBeginDocument{%
 }

\copyrightyear{2026}
\acmYear{2026}
\setcopyright{rightsretained} % for submission version
\acmJournal{TOSEM}

\begin{document}

\title{Comparing Humans and LLMs in Software Engineering Research}

% --------------------------------------------------
% Authors
% --------------------------------------------------

\author{Marc Herrmann}
\orcid{0000-0002-3951-3300}
\author{Tolga Çakır}
\orcid{0009-0008-0530-2549}
\author{Michael Mircea}
\orcid{0009-0007-6783-4981}
\author{Elisa Schmid}
\orcid{0009-0006-2498-9986}
\author{\\Martin Obaidi}
\orcid{0000-0001-9217-3934}
\author{Kurt Schneider}
\orcid{0000-0002-7456-8323}
\affiliation{%
  \institution{Leibniz University Hannover}
  \department{Software Engineering Group}
  \city{Hannover}
  \country{Germany}
}
\email{marc.herrmann@inf.uni-hannover.de}
\email{tolga.cakir@alumni-uni-hannover.de}
\email{michael.mircea@inf.uni-hannover.de}
\email{elisa.schmid@inf.uni-hannover.de}
\email{martin.obaidi@inf.uni-hannover.de}
\email{kurt.schneider@inf.uni-hannover.de}

\renewcommand{\shortauthors}{Herrmann et al.}

% --------------------------------------------------
% Abstract
% --------------------------------------------------

\begin{abstract}
Empirical studies increasingly compare large language models (LLMs) with human performance in software engineering tasks. These studies use a wide range of evaluation practices and study designs, yet little is known about how such comparisons were designed, justified, and reported in practice.

This is a problem because conclusions about LLM capability depend directly on assumptions about fairness, comparability, and evaluation. When these assumptions remain implicit or inconsistently documented, results become difficult to interpret, reproduce, and compare across studies.

We conducted a systematic mapping study of 45 empirical studies published between January 2023 and June 2025 to investigate current methodological practice in human--LLM comparisons. Using an existing reference model as an analytical lens, we identify recurring methodological patterns across the literature.

Our analysis reveals consistent differences in the design, reporting, and interpretation of human--LLM comparisons. Many studies justify comparability conditions to varying degrees, use predominantly descriptive evidence, and report information on fairness and reproducibility inconsistently. While prompts are frequently shared, inference parameters and prompting strategies are reported less often.

From these findings, we derive minimum reporting requirements for future human--LLM comparison studies and identify methodological considerations not captured by existing guidance. These findings motivate refinements to the reference model and a benchmark-oriented variant that better supports emerging evaluation designs.
\end{abstract}

% --------------------------------------------------
% CCS Concepts
% --------------------------------------------------



% --------------------------------------------------
% Keywords
% --------------------------------------------------


% --------------------------------------------------
% Make Title
% --------------------------------------------------

\maketitle

\fancypagestyle{plain}{%
  \renewcommand{\headrulewidth}{0pt}%
  \fancyhf{}%
  \fancyfoot[C]{\textit{{Preprint --- do not distribute.}}}%
}
\thispagestyle{plain}

\section{Introduction}
\label{sec:introduction}

In recent years, \glspl{llm} such as \gls{gpt} have demonstrated capabilities previously attributed exclusively to humans~\cite{Chang2024}. In several domains, \glspl{llm} can compete with or even surpass human performance~\cite{VanVeen2024, Katz2024}. Reflecting this trend, there is a growing body of studies that empirically compare \glspl{llm} with humans in \gls{se} tasks. These comparisons increasingly influence perceptions of AI capability, automation potential, and human replaceability in software engineering practice.

Comparing \glspl{llm} with humans, however, introduces methodological challenges that do not arise in traditional human-to-human (or LLM-to-LLM) experiments. Humans rely on implicit contextual and role-specific knowledge, whereas \glspl{llm} receive context through prompts~\cite{Schneider2025}. Inference parameters and prompt engineering further influence model behavior and reproducibility~\cite{Renze2024, Schulhoff2024}. As a result, the experimental fairness (i.e., whether humans and \glspl{llm} were evaluated under comparable conditions regarding context, tools, task information, and evaluation criteria), transparency, and comparability of human--LLM evaluations often remain unclear.

Despite the rapidly growing number of empirical human--LLM comparison studies, little is known about the methodological practices that characterize this emerging body of research. Consequently, it remains unclear which assumptions, reporting practices, evaluation strategies, and fairness considerations currently shape conclusions about \gls{llm} capabilities in software engineering.

To structure such comparisons, Schneider et al.~\cite{Schneider2025} proposed a reference model that represents human--LLM comparisons as information flows across key decision points, ranging from the formulation of study objectives and task design to analysis, comparison, and interpretation. The model was derived from 26 papers and subsequently applied to three studies, providing an initial conceptual structure for making methodological assumptions in human--LLM comparisons explicit~\cite{Schneider2025}. However, its applicability to a broader, more diverse corpus has not yet been systematically examined.

To investigate these methodological practices and the applicability of the reference model, we conducted a systematic mapping study of 45 peer-reviewed studies published between January~2023 and June~2025. We use the reference model proposed by Schneider et al.~\cite{Schneider2025} as an analytical framework for systematically characterizing how human--LLM comparisons were designed, evaluated, interpreted, and reported. This enables us to identify methodological patterns, implicit assumptions, and methodological gaps across the current body of empirical \gls{se} research. We address the following research questions:

\begin{description}[leftmargin=2em, labelindent=1em, itemsep=0.2em]

\item[\faQuestionCircle$\,$\textbf{RQ1:}] 
\textit{How were human--LLM comparisons designed with respect to task comparability and fairness?}

\item[\faQuestionCircle$\,$\textbf{RQ2:}] 
\textit{Which methods were used to evaluate outputs produced by humans and LLMs, and how do they align with study objectives?}

\item[\faQuestionCircle$\,$\textbf{RQ3:}] 
\textit{Which methodological gaps, ambiguities, and implicit assumptions emerge in human--LLM comparisons?}

\end{description}

This paper makes three contributions:
\begin{enumerate}
    \item It provides a systematic characterization of methodological practices across 45 studies comparing \glspl{llm} with humans in \gls{se}, identifying patterns in task comparability, fairness, statistical evaluation, transparency, and reporting. For example, 60\,\% of studies report identical tasks yet 24\,\% do not explicitly address fairness, descriptive comparisons dominate (89\,\%), and significance tests are reported in a minority of cases (38\,\%).
    
    \item It derives empirical methodological insights into recurring gaps and ambiguities in current human--LLM comparison studies and uses these findings to motivate evidence-based refinements to existing methodological guidance, including explicit prompt modeling, iterative prompt refinement, and a benchmark-oriented model variant.
    
    \item It presents evidence-based recommendations, including a reporting checklist, to improve the transparency, reproducibility, and comparability of future human--LLM comparison studies.
\end{enumerate}

\section{Background and Related Work}
\label{sec:background}

Existing research examines what \glspl{llm} can accomplish in \gls{se} and aggregates reported outcomes across a broad range of studies. Hou et al.~\cite{Hou2024a} conduct a comprehensive \gls{slr} of 395 primary studies. Their review maps the state of \gls{llm} application in \gls{se}, covering \gls{llm} architectures, data collection and processing methods, optimization and evaluation strategies, and 85 specific \gls{se} tasks~\cite{Hou2024a}.

Beyond software engineering, recent work has highlighted methodological challenges in evaluating and comparing LLM performance, including benchmark contamination~\cite{xu2024benchmarkdatacontaminationlarge}, prompt sensitivity~\cite{razavi2025promptsensitivity}, and reproducibility concerns~\cite{siddiq2025largelanguagemodelssoftware}. These challenges illustrate that observed LLM performance can depend not only on the underlying task, but also on how tasks were instantiated, prompts were formulated, and evaluation procedures were conducted.

However, neither these works nor existing \gls{se} reviews systematically examine how human--LLM comparisons were designed and evaluated in empirical software-engineering studies. In particular, they do not characterize whether tasks were formulated comparably for humans and \glspl{llm}, which human populations serve as comparison baselines~\cite{Atari2023}, how comparison conditions were made explicit, or which methods were used to evaluate and statistically compare the resulting outputs. These aspects were particularly relevant because human responses vary across participants, whereas LLM outputs can vary across prompts, inference settings, and repeated executions.

\subsection{Reference Model}
\label{sec:reference_model}

\begin{figure}[tb]
\includegraphics[width=\textwidth]{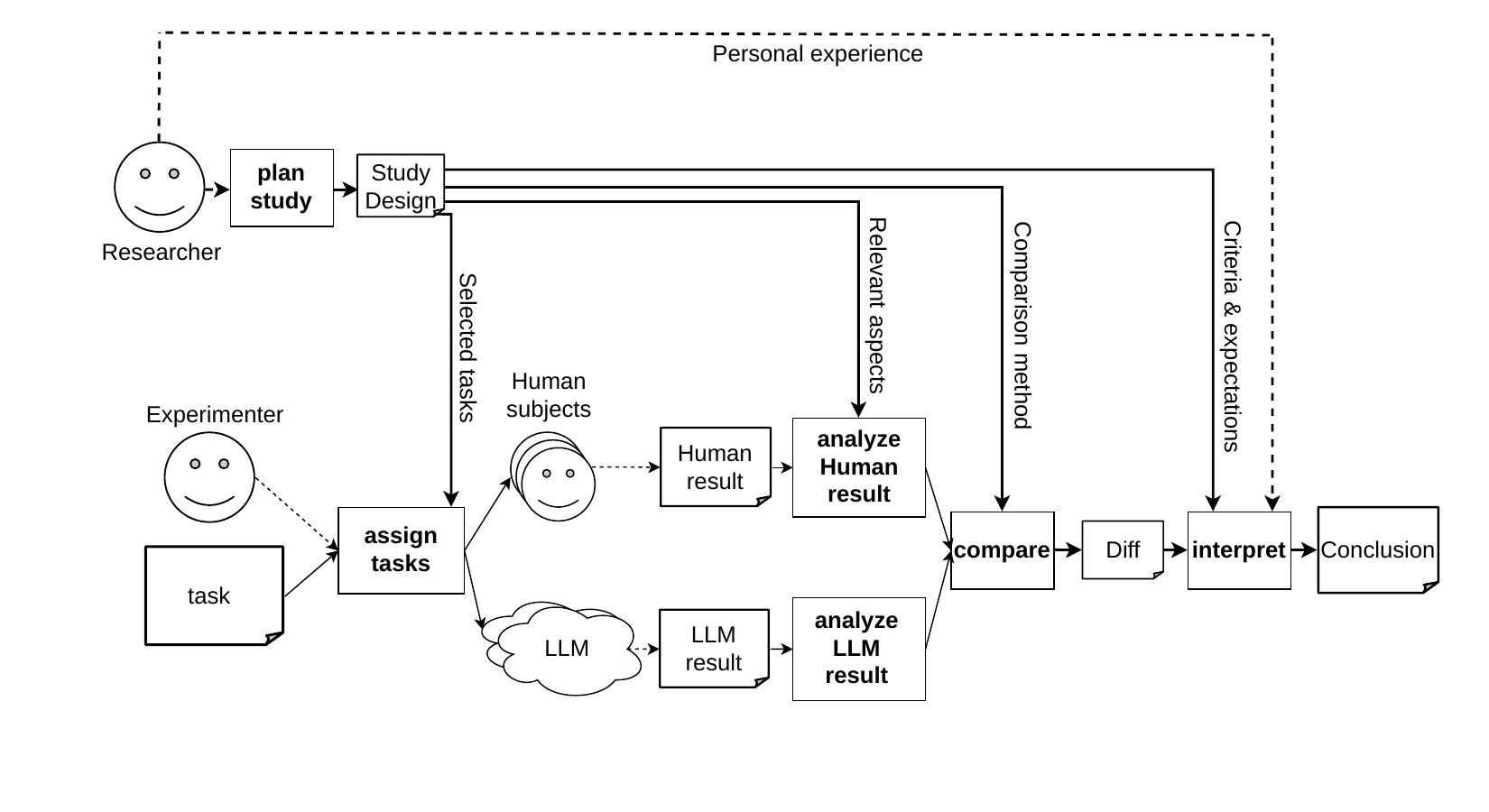}
\caption{Reference model for empirical studies comparing \glspl{llm} with humans (taken from \cite{Schneider2025}). In FLOW notation \cite{Stapel2014}, rectangles represent activities, document symbols represent explicit information, and solid arrows denote documented, traceable flows. Dashed arrows denote ephemeral, partially reproducible channels, such as the variability in result generation by both \glspl{llm} and humans. Control information enters activities from above, here representing study-design specifications that guide downstream steps without becoming result artifacts.}
\label{fig:reference_flow}
\end{figure}

\citeauthor{Schneider2025} proposed a reference model for empirical studies comparing \glspl{llm} with humans. The model structures these comparisons as information flows, visualized using FLOW notation~\cite{Schneider2025,Stapel2014}. It covers key decision points from study objectives through task design, analysis, comparison, and interpretation. The model further distinguishes three purpose categories: \textit{Feasibility}, \textit{Quality Criterion}, and \textit{Replacement}~\cite{Schneider2025}. It is intended as a guide and checklist for planning and reporting and as an analytical lens for comparing studies rather than as a rigid schema.

However, the reference model was derived from 26 papers and evaluated on only three studies~\cite{Schneider2025}. Its applicability across a broader and more diverse body of empirical \gls{se} research therefore remains unclear. Our study addresses this gap by applying the reference model to 45 peer-reviewed studies published between January~2023 and June~2025.

\section{Methodology}
\label{sec:methodology}
This study is designed as a systematic mapping study following the guidelines of \citeauthor{Petersen2008} \cite{Petersen2008, Petersen2015}. While the mapping study provides a systematic overview of a research area, the analytical core of this work is the application of the reference model proposed by \citeauthor{Schneider2025} \cite{Schneider2025}. By applying the model to each study, we characterize how comparisons were designed, evaluated, and reported across the corpus.

Selected elements of the guidelines by \citeauthor{Kitchenham2007} were adapted to support the quality assessment and structured data extraction, following the simplified form proposed for individual researchers \cite{Kitchenham2007}. Limitations arising from this approach, particularly regarding subjectivity in study selection and quality assessment, are discussed in Sections~\ref{sec:discussion} and \ref{sec:threats}. To verify reproducibility, a test-retest procedure was conducted on a random sample of studies.

\subsection{Search Strategy and Study Selection}
The starting point of this mapping study was the manual search conducted by \citeauthor{Schneider2025} \cite{Schneider2025} and the search string developed therein, which was iteratively adapted and refined for this study. With the revised version of this search string, a database search was conducted in Scopus\footnote{\url{https://www.scopus.com}}, IEEE Xplore\footnote{\url{https://ieeexplore.ieee.org}}, ACM Digital Library\footnote{\url{https://dl.acm.org}}, and SpringerLink\footnote{\url{https://link.springer.com}}. The selection of four digital libraries followed the recommendation endorsed by \citeauthor{Petersen2015} and \citeauthor{Kitchenham2007} that a systematic study in the \gls{se} domain should ideally consult at least four databases to achieve comprehensive coverage of relevant studies \cite{Kitchenham2007, Petersen2015}.

\begin{figure*}[!t]
\centering
\begin{tikzpicture}[
  node distance=10mm and 8mm,
  font=\small,
  every node/.style={font=\small},
  main/.style={draw, fill=white, text width=5cm, minimum height=1.1cm, align=center, inner sep=4pt},
  excl/.style={draw, fill=gray!15, text width=5.5cm, minimum height=1.1cm, align=left, inner sep=4pt},
  arr/.style={-{Latex[length=2.5mm]}, thick}
]

% --- Identification (combined sources) ---
\node[main] (identified) {%
  \textbf{Studies identified} ($n$ = 831): \\
  Scopus~(206) \quad IEEE~Xplore~(269) \\
  ACM~(169) \quad SpringerLink~(161) \\
  \citeauthor{Schneider2025} \cite{Schneider2025} ($n$ = 26)
};
\node[excl, right=of identified] (prescreen) {%
  \textbf{Automated Screening} ($n$ = 142): \\
  Duplicate records ($n$ = 87) \\
  Missing author ($n$ = 26) \\
  Language \& publication date ($n$ = 17) \\
  Preprint ($n$ = 12)
};
\draw[arr] (identified) -- (prescreen);

% --- Title & Abstract Screening ---
\node[main, below=of identified] (screened) {\textbf{Studies after filtering} ($n$ = 689)};
\draw[arr] (identified) -- (screened);
\node[excl, right=of screened] (excl_ta) {%
  \textbf{Title \& Abstract Screening} ($n$ = 584): \\
  Out of scope ($n$ = 582) \\
  Publication type ($n$ = 2)
};
\draw[arr] (screened) -- (excl_ta);

% --- Full-text screening ---
\node[main, below=of screened] (assessed) {\textbf{Studies assessed full text} ($n$ = 105)};
\draw[arr] (screened) -- (assessed);
\node[excl, right=of assessed] (excl_ft) {%
  \textbf{Full-Text Screening} ($n$ = 60): \\
  Did not meet study criteria ($n$ = 56) \\
  Not accessible ($n$ = 4)
};
\draw[arr] (assessed) -- (excl_ft);

% --- Included ---
\node[main, below=of assessed] (included) {\textbf{Studies included in analysis} ($n$ = 45)};
\draw[arr] (assessed) -- (included);

\end{tikzpicture}
\caption{Overview of the database search and screening process.}
\label{fig:overview_search}
\end{figure*}
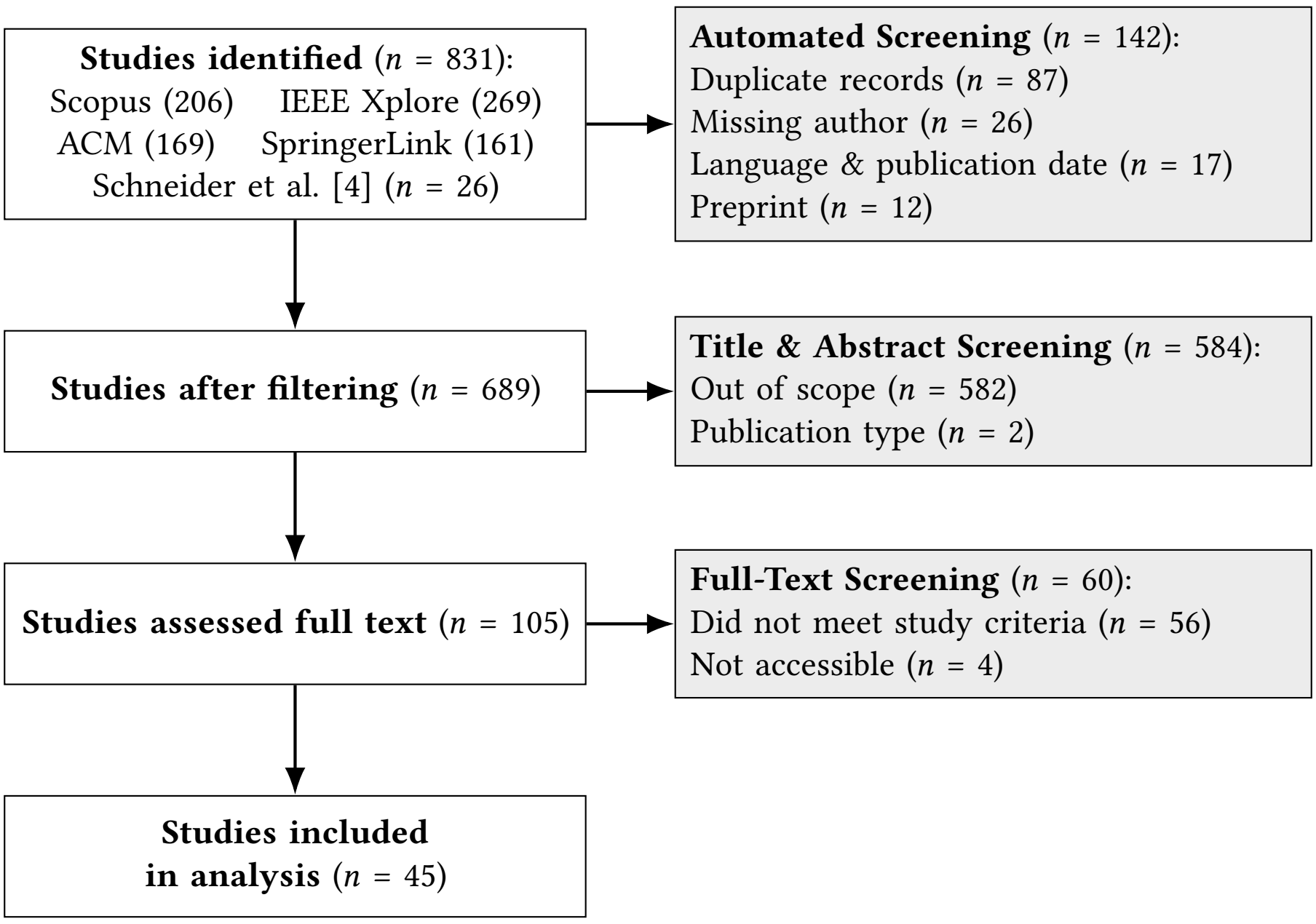

Subsequently, the search results were consolidated, duplicates were removed, and the studies were screened step-by-step according to the inclusion and exclusion criteria. In the next step, the included studies were assessed using defined quality criteria, and data were extracted for application of the reference model. An overview of the database search and screening process is shown in \autoref{fig:overview_search}. The following sections describe the methodological approach in detail.

\subsubsection{Database Search}
\label{sec:database_search}
The database search was conducted on July 28, 2025. Results were limited to studies published between January 1, 2023 and June 30, 2025 to ensure reproducibility. For databases not supporting exact-date queries, year-level filters were applied and refined through manual filtering.

The search string formulated by \citeauthor{Schneider2025} \cite{Schneider2025} served as a template:

\begin{tcolorbox}
(LLM OR ChatGPT) AND (human OR person) AND (empirical OR compar)
\end{tcolorbox}

The refined version of the search string includes the written-out forms of \gls{llm} and \gls{gpt} and additionally covers GPT models beyond ChatGPT. The search string follows a two-step architecture: in the first part, the search is deliberately broadened through OR connections to capture as many publications on \glspl{llm} as possible, regardless of specific model names. In the second part, this result set is progressively narrowed through additional AND-connected terms by retaining only publications with references to humans, empirical methods, and the subject areas of software engineering and software development. \autoref{tab:scopus_filter} illustrates the step-by-step narrowing of the result set using Scopus as an example, through successive addition of filter conditions.

Wildcard characters were used to capture additional word variants; for example, \texttt{empir*} matches \textit{empiric}, \textit{empirical}, and \textit{empirically}, and \texttt{compar*} matches \textit{comparative}, \textit{compare}, and \textit{comparison}. This increases the number of included studies in the first step, while the combination with the restrictive terms in the second step largely excludes publications that lack an empirical comparison between \glspl{llm} and humans or a connection to software engineering and software development.

The search string was applied to titles, abstracts, and keywords. \autoref{lst:scopus} shows the final version used on Scopus, and \autoref{tab:scopus_filter} traces how successive filter conditions narrowed the result set from 312{,}945 to 286 publications.

\begin{lstlisting}[
  style=searchstring,
  caption={Search String: Scopus},
  label=lst:scopus,
  float
]
TITLE-ABS-KEY (((
    ("Large Language" OR AI OR Pretrained OR Pre-trained)
    AND Model)
    OR LLM OR ChatGPT OR GPT)
  AND (human OR person)
  AND (empir* OR compar*)
  AND ("software engineer*" OR "software develop*"))
AND PUBYEAR > 2022 AND PUBYEAR < 2026
\end{lstlisting}

\begin{table}[ht]
\caption{Step-by-step refinement of the search string in Scopus}
\label{tab:scopus_filter}
\begin{threeparttable}
\begin{tabular}{p{0.08\linewidth} p{0.70\linewidth} p{0.12\linewidth}}
\toprule
Step & Search Condition & Hits\tnote{a} \\
\midrule
1 &
\texttt{TITLE-ABS-KEY((((\enquote{Large Language} OR AI OR Pretrained OR Pre-trained) AND Model) OR LLM OR ChatGPT OR GPT)}
& 312,945 \\
\midrule
2 &
\texttt{AND (human OR person)}
& 97,920 \\
\midrule
3 &
\texttt{AND (empir* OR compar*)}
& 30,675 \\
\midrule
4 &
\texttt{AND (\enquote{software engineer*} OR \enquote{software develop*}))}
& 339 \\
\midrule
5 &
\texttt{AND PUBYEAR > 2022 AND PUBYEAR < 2026}
& 286 \\
\bottomrule
\end{tabular}
\begin{tablenotes}
\footnotesize
\item[a] Search conducted on December 18, 2025. Hit counts may vary in subsequent searches.
\end{tablenotes}
\end{threeparttable}
\end{table}

% TODO: Cite supplementary materials
Database-specific adjustments were necessary. For IEEE Xplore, the extended search was conducted through the command search interface, with additional filters restricting results to journals and conferences. SpringerLink did not support restricting the query to title, abstract, and keywords and thus effectively functioned as a full-text search, leading to an increased number of irrelevant hits. The ACM Digital Library required a combination of separate field-specific queries. The complete search strings for all four databases were provided in the
supplementary material.

\subsubsection{Inclusion and Exclusion Criteria}

The inclusion and exclusion criteria defined in \autoref{tab:inclusion_criteria} and \autoref{tab:exclusion_criteria} serve to make the selection process transparent and reproducible. The criteria were derived from the research questions of this study, following \citeauthor{Petersen2015} \cite{Petersen2015} and building on the criteria of \citeauthor{Kitchenham2007} \cite{Kitchenham2007}.

\paragraph{Inclusion Criteria}

\begin{table}[ht]
\caption{Inclusion Criteria}
\label{tab:inclusion_criteria}
\begin{tabular}{p{0.03\linewidth} p{0.90\linewidth}}
\toprule
ID & Description \\
\midrule
I1 & The publication contains an empirical study or experiment that compares \glspl{llm} and humans. \\
I2 & The publication focuses on software engineering or software development as its central theme. \\
I3 & The publication is a peer-reviewed journal article or conference paper. \\
I4 & The publication date falls between January 1, 2023 and June 30, 2025. \\
I5 & The publication is written in English. \\
\bottomrule
\end{tabular}
\end{table}

I1 ensures that only empirical publications in which \glspl{llm} and humans were actually compared were considered, thereby providing a suitable basis for the application and refinement of the reference model.

I2 limits the selection to software engineering and software development, excluding domains such as medicine, law, or robotics, which also compare \glspl{llm} and humans but address different research questions.

I3 restricts the selection to peer-reviewed journal articles and conference papers, thereby excluding gray literature such as preprints without peer review or theses. Approaches that systematically include gray literature were typically treated as a separate review format \cite{Garousi2019}.

I4 limits the publication period to January 1, 2023 through June 30, 2025, to account for the highly dynamic development of \glspl{llm} on the one hand and to ensure the currency of the included studies, and on the other hand keep the corpus manageable in scope. Criterion I4 is applied in addition to database filtering to resolve metadata inconsistencies, e.g., for studies accepted before the cutoff date but published afterward. Furthermore, databases such as Scopus only support filtering by publication year rather than exact dates, necessitating subsequent manual filtering.

I5 restricts the language to English to avoid errors in translation and interpretation.

\paragraph{Exclusion Criteria}

\begin{table}[ht]
\caption{Exclusion Criteria}
\label{tab:exclusion_criteria}
\begin{tabular}{p{0.03\linewidth} p{0.90\linewidth}}
\toprule
ID & Description \\
\midrule
E1 & The publication is a meta-analysis, secondary, or tertiary study. \\
E2 & The full publication is not accessible. \\
E3 & If the same study exists in multiple versions, only the most recent version is considered. \\
E4 & In the study, human subjects merely evaluate the output of the \gls{llm}. \\
E5 & The comparison with humans is conducted exclusively indirectly through the execution of a benchmark suite and is limited to the resulting benchmark scores. \\
\bottomrule
\end{tabular}
\end{table}

E1 excludes meta-analyses, secondary, and tertiary studies. The application of the reference model requires reports on empirical comparisons between \glspl{llm} and humans, which were typically found only in primary studies.

E2 excludes publications whose full texts were not accessible. This includes publications that were neither freely available through the campus license of Leibniz University Hannover or the \gls{tib}\footnote{\url{https://www.tib.eu}}, nor available as open access or on academic platforms such as ResearchGate\footnote{\url{https://www.researchgate.net}} or arXiv\footnote{\url{https://arxiv.org}}.

E3 ensures that studies available in multiple versions, such as a conference paper and a journal article, were not counted twice. Within the publication period under consideration, only the most recent version is included.

E4 excludes studies in which human subjects merely evaluate the output of a \gls{llm} without performing the same task themselves, as in such cases the human serves not as a direct control or comparison group but only as an evaluator.

E5 covers studies in which the comparison between \glspl{llm} and humans is conducted exclusively indirectly through the execution of a benchmark suite and is limited to aggregated benchmark scores. Such studies were excluded because no human subjects were recruited and no common framework conditions were defined, making it impossible to meaningfully apply key aspects of the reference model. Exempted were studies that use human reference data from a benchmark suite to derive independent analyses, as well as studies that create their own benchmarks by recruiting human subjects and compare these with \glspl{llm}.

\subsubsection{Screening}
Search results from all four databases were exported, converted to a common Bib\TeX{} format, and consolidated in the reference manager JabRef\footnote{\url{https://jabref.org}}. Metadata were completed via \gls{doi} lookup. Duplicates were identified by automated matching, verified manually, and merged by retaining the more complete record.

The remaining entries were screened in three iterative stages against the criteria defined in \autoref{tab:inclusion_criteria} and \autoref{tab:exclusion_criteria}. Entries were first reviewed by title and classified as \enquote{included}, \enquote{excluded}, or \enquote{uncertain}. Uncertain entries advanced to abstract screening, where missing abstracts were supplemented via \gls{doi} lookup or web search. Entries that could not be conclusively excluded based on the abstract were carried forward to full-text screening, in which the inclusion and exclusion criteria were reapplied to the full text and, where available, supplementary materials. Inaccessible full texts were excluded under criterion E2.

Particular attention was paid to the study design and the specific tasks assigned to \glspl{llm} and humans. Studies such as \citeauthor{Bajpai2024} \cite{Bajpai2024}, in which only different \glspl{llm} or \gls{llm} configurations were compared with one another and no human comparison or control group performed comparable tasks without \gls{llm} support, were excluded for failing to meet inclusion criterion I1. Likewise, studies in which humans participated only as \gls{hitl} to improve \gls{llm} performance through feedback, such as \citeauthor{Zhang2023} \cite{Zhang2023}, were excluded under exclusion criterion E4. Studies with multiple sub-studies were included, provided at least one sub-study contained an explicit empirical comparison between \glspl{llm} and humans.

The database search and multi-stage screening yielded 45 primary studies for analysis \cite{Aljohani2025, Arun2025, AslanOguz2024, Bragilovski2025, Choudhuri2024, DeBari2024, Fantechi2024, Fischer2025, Franzosi2025, Garaccione2025, Garcia2024, Hou2024, Hsueh2024, Huang2024, Jamil2025, Kekuel2024, Ko2025, Krishna2024, Ksontini2025, Li2024, MarczakCzajka2023, Michelutti2024, Miranda2024, MoradiDakhel2023, Nam2024, Nascimento2023, Olmez2024, Paltenghi2024, Peteliev2025, Ronanki2023, Ronanki2023a, Seifert2024, Shahriary2025, Shi2024, Shoufan2023, Tufano2025, Vaishampayan2025, Vartziotis2024, Vazquez2023, Voria2025, Wang2024, Xu2023, Xu2025, Zhang2025, Zheng2025}. Our corpus was dominated by studies retrieved from IEEE Xplore (24) and Scopus (13), followed by ACM Digital Library (7) and SpringerLink (1).

\subsubsection{Quality Assessment}
\label{sec:quality_assessment_method}
Although quality assessment is optional in systematic mapping studies \cite{Petersen2015}, we assessed the methodological quality of the included studies to characterize the corpus. The quality criteria proposed by \citeauthor{Dyba2008} and \citeauthor{Kitchenham2007} \cite{Dyba2008, Kitchenham2007} served as the foundation of this assessment; according to a tertiary study by \citeauthor{Zhou2015}, these represent the two most frequently used approaches \cite{Zhou2015}.

\begin{table}[ht]
\caption{Quality Criteria}
\label{tab:quality_criteria}
\begin{tabular}{p{0.03\linewidth} p{0.78\linewidth} p{0.10\linewidth}}
\toprule
ID & Question & Rating \\
\midrule
Q1 & Is the content of the publication based on empirical research (rather than on anecdotal reports or expert opinions)? & Y, N \\
Q2 & Were the objectives of the study clearly stated? & Y, N \\
Q3 & Is the context in which the study was conducted sufficiently described? & Y, N \\
Q4 & Is the study design appropriate for the stated objectives? & Y, N \\
Q5 & Is the recruitment strategy suitable for achieving the objectives of the study? & Y, N, N/A \\
Q6 & Does a comparison or control group exist? & Y, N \\
Q7 & Were the data collection methods adequately described? & Y, N \\
Q8 & Is the data analysis described in a methodologically transparent manner? & Y, N \\
Q9 & Were potential biases and their effects on the study results adequately addressed? & Y, N \\
Q10 & Were the results of the study presented clearly and comprehensibly? & Y, N \\
Q11 & Does the study offer a recognizable contribution to research or practice? & Y, N \\
\bottomrule
\end{tabular}
\end{table}

Each criterion was rated as \enquote{Yes} (Y), \enquote{No} (N), or \enquote{Not Applicable} (N/A). A rating of \enquote{Yes} corresponded to one point, while \enquote{No} and \enquote{Not Applicable} were scored with zero points \cite{Kitchenham2007}.

The quality criteria listed in \autoref{tab:quality_criteria} were evaluated in detail as follows \cite{Kitchenham2007}:
\begin{description}
  \item[Q1] Y, if the study is based on empirical data, such as experiments, surveys, or observational studies; N, if no data collection method is described and the publication is purely opinion-based.
  \item[Q2] Y, if the study objectives were explicitly stated or listed in the form of research questions; N, if the objectives remain only implicit or cannot be unambiguously derived from the text.
  \item[Q3] Y, if the study context, such as framework conditions, setting, and task design, is described so that the conduct and interpretation of results were comprehensible; N, if essential contextual information is missing or presented only vaguely.
  \item[Q4] Y, if the chosen study design is demonstrably suitable for answering the research question and is plausibly justified in the text or is recognizably appropriate; N, if the study design does not match the objectives or the rationale for the chosen design is not clearly comprehensible.
  \item[Q5] Y, if the recruitment strategy for participants or the selection of the investigated units, such as selected datasets or repositories, is described and is consistent with the objectives; N, if recruitment or selection remains unclear or is obviously unsuitable for answering the research question, e.g., if exclusively inexperienced students serve as subjects for a study on professional software development without reflecting on this limitation; N/A, if no independent recruitment of participants takes place and exclusively external or predefined datasets were used whose composition cannot be influenced.
  \item[Q6] Y, if an explicit comparison or control group is clearly defined and described as such; N, if only one condition is investigated or comparisons were made without clearly delineated groups.
  \item[Q7] Y, if the data collection methods, such as structured questionnaires, were described so that the procedure is fundamentally replicable; N, if data collection is documented only superficially or not at all.
  \item[Q8] Y, if the data analysis, such as the statistical tests, metrics, or qualitative evaluations used, is described in a methodologically transparent manner and linked to the collected data; N, if only results were reported without providing a comprehensible explanation of the analytical procedure.
  \item[Q9] Y, if potential biases were at least named and their possible effects briefly discussed; N, if potential biases were not addressed despite being apparent from the study design.
  \item[Q10] Y, if the results were presented in a structured manner and in relation to the research questions or objectives; N, if the presentation is unstructured or so unclear that the results were difficult or impossible to follow.
  \item[Q11] Y, if the study offers a recognizable contribution beyond the existing state of research, such as new empirical evidence or new settings involving \glspl{llm} and humans; N, if no substantive contribution beyond what is already known is apparent or if the added value is not clearly articulated in the publication.
\end{description}

\subsubsection{Data Extraction}
Data extraction was carried out using a structured extraction form in the format proposed by \citeauthor{Kitchenham2007} \cite{Kitchenham2007}. The form was adapted for the objectives of this study by incorporating, alongside bibliographic metadata, the core aspects described in the reference model by \citeauthor{Schneider2025} \cite{Schneider2025}.

The extraction of these features constitutes the application of the reference model to the primary studies. The overview table in \citeauthor{Schneider2025} \cite{Schneider2025} served as the starting point for the core aspects, which were iteratively supplemented with additional relevant features as the study progressed.

\paragraph{Metadata}
To characterize the study corpus, standardized bibliographic and document-related metadata were first collected.

\begin{enumerate}
  \itemsep 0em
  \item Authors (String)
  \item Title (String)
  \item Publication Year (Integer)
  \item Journal (String)
  \item Cited By (Integer)
  \item DOI (String)
  \item URL (String)
  \item Abstract (String)
  \item Keywords (String)
  \item References (String)
  \item Language (String)
  \item Document Type (String, Article/In Proceedings/Presentation)
  \item Publication Status (String, Final/Review)
\end{enumerate}

\paragraph{Application of the Reference Model (\citeauthor{Schneider2025})}
In the next step, the core aspects of the reference model were extracted to make objectives, task design, analysis, comparison methods, and interpretation comparable within a unified schema.

\begin{enumerate}
  \itemsep 0em
  \item Objective (e.g., investigate the ability of \glspl{llm} to generate efficient code)
  \item LLM Details (Model, Version)
  \item Selected Tasks (e.g., coding puzzles with/without ChatGPT support)
  \item Analysis of Results (e.g., calculation of a score)
  \item Comparison Method (e.g., ANOVA)
  \item Interpretation (e.g., increased efficiency when using an \gls{llm})
\end{enumerate}

\paragraph{Reference Model (Supplement)}
In addition to the core aspects, further features were recorded that focus specifically on transparency, comparability, and reporting. Dichotomous features were coded as \enquote{Y/N}, with \enquote{?} reserved for cases of unclear or only implicit reporting.

\begin{enumerate}
  \itemsep 0em
  \item were expectations explicitly stated? (Y/N/?)
  \item Description of human participants (e.g., experience level, demographics)
  \item LLM configuration (e.g., prompt engineering details, parameters)
  \item Which diagram types were used to visualize the results? (e.g., bar chart, box plot)
  \item Is fairness between LLMs and humans addressed? (Y/N/?)
  \item Is reproducibility ensured (code/data available)? (Y/N/?)
\end{enumerate}

\section{Results}
\label{sec:results}
In the following, we present the results of our systematic mapping study. We first provide an overview of the study corpus in \autoref{sec:study-corpus}, including bibliographic characteristics and subject areas. We then evaluate the quality assessment of the included studies in \autoref{sec:quality_assessment}.

The core of this chapter, \autoref{sec:reference_model_application}, applies the reference model by \citeauthor{Schneider2025} \cite{Schneider2025}. We examine how objectives, task design, analysis and comparison methods, and reported interpretations were structured and documented across the studies. Beyond the core aspects described in the original work, \autoref{sec:additional_features} presents additional extracted features such as \gls{llm} configurations, reproducibility indicators, and visualizations.

We present a classification and discussion of the findings in \autoref{sec:discussion}.

\subsection{Study Corpus}
\label{sec:study-corpus}

\subsubsection{Search and Screening Results}
\label{sec:search-and-screening-results}
\autoref{tab:screening_results} shows the results of the database search and the multi-stage screening process. The initial search across the four databases, supplemented by manual additions from the original work by \citeauthor{Schneider2025} \cite{Schneider2025}, yielded a total of 831 records. After deduplication, 718 unique entries remained. Title \& abstract screening reduced the corpus to 105 potentially relevant publications. In the subsequent full-text screening, 60 further studies were excluded, resulting in a total of 45 primary studies included in the analysis.

\begin{table}[ht]
\caption{Database search and screening results by source.}
\label{tab:screening_results}
\begin{tabularx}{\textwidth}{Xrrrr}
\toprule
Source & Initial & Automated & Title \& Abstract & Full-Text \\
\midrule
ACM Digital Library        & 169 & 151 & 24 & 7 \\
IEEE Xplore                & 269 & 264 & 49 & 24 \\
\citeauthor{Schneider2025} & 26  & 14  & 3  & 0 \\
Scopus                     & 206 & 104 & 24 & 13 \\
SpringerLink               & 161 & 156 & 5  & 1 \\
\midrule
\textbf{Total} & \textbf{831} & \textbf{689} & \textbf{105} & \textbf{45} \\
\bottomrule
\end{tabularx}
\begin{tablenotes}
\footnotesize
\item \textit{Note:} Search conducted on July 28, 2025. Hit counts may vary in subsequent searches.
\end{tablenotes}
\end{table}

Regarding the source distribution shown in \autoref{tab:screening_results}, it should be noted that when merging duplicates, the more complete bibliographic entry was retained in each case. The assigned source therefore does not necessarily correspond to the original publication venue. The final corpus contains the majority of studies from IEEE Xplore (24) and Scopus (13), followed by ACM Digital Library (7) and SpringerLink (1).

Notably, none of the 26 entries originally listed in the work by \citeauthor{Schneider2025} were included in the final selection in their listed form. This can be attributed to two factors. First, \citeauthor{Schneider2025} \cite{Schneider2025} adopted an interdisciplinary approach that also included studies from psychology and the social sciences, among other fields.

In contrast, this study is restricted to the software engineering domain as specified by inclusion criterion I2 (cf.\ \autoref{tab:inclusion_criteria}), which led to the exclusion of 24 of the 26 entries during screening. Second, the dataset of \citeauthor{Schneider2025} contains a substantial proportion of preprints. In accordance with inclusion criterion I3 (cf.\ \autoref{tab:inclusion_criteria}), 13 of the 26 entries were therefore not included. Both exclusion reasons may overlap.

A special case concerns the work by \citeauthor{Nascimento2023}: while the dataset of \citeauthor{Schneider2025} still lists the preprint \cite{Nascimento2023a}, the database search conducted here included the now published and peer-reviewed version \cite{Nascimento2023}. In terms of content, one study from the original corpus of \citeauthor{Schneider2025} is thus part of the analysis in its updated form.

\subsubsection{Bibliographic Characteristics}

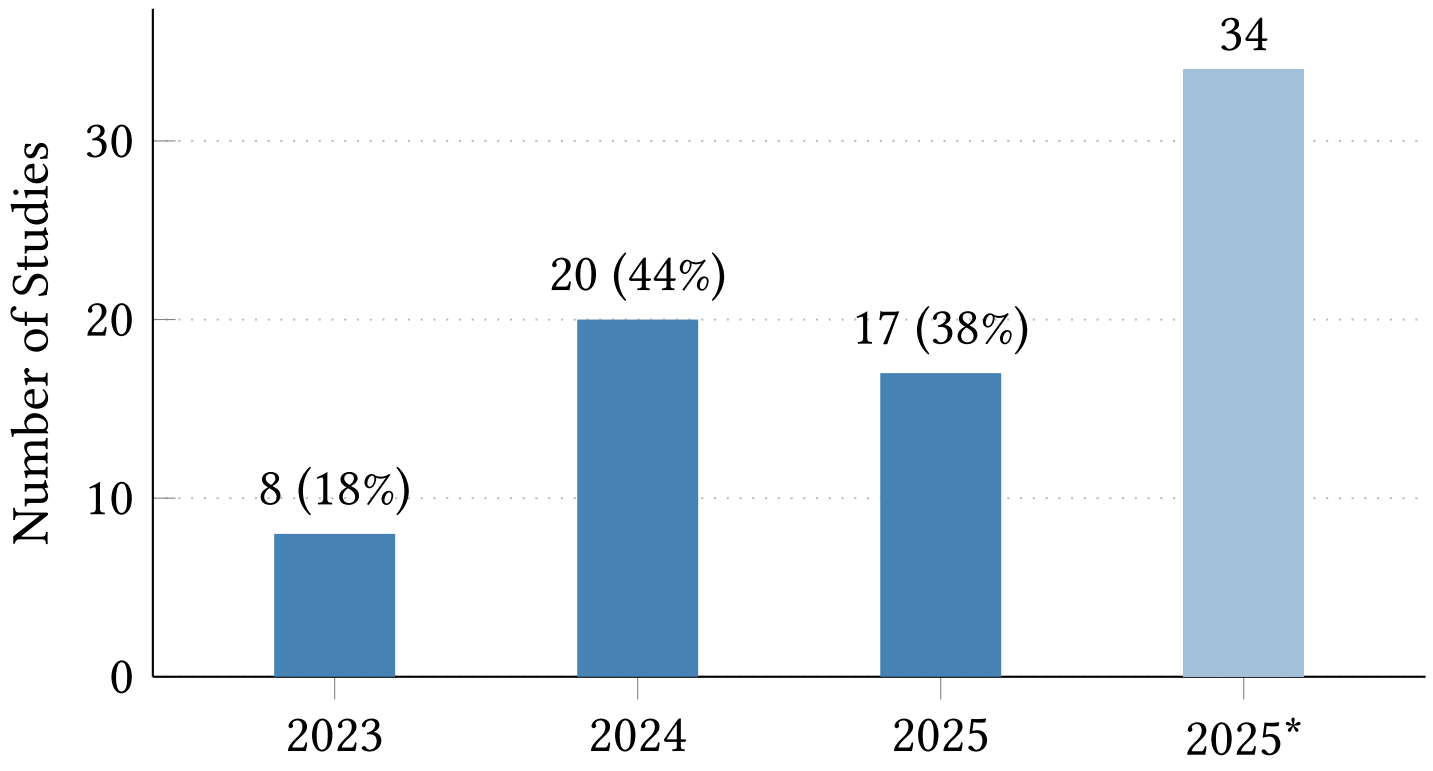
\begin{figure}[htbp]
\centering
\begin{tikzpicture}
  \begin{axis}[
    ybar,
    bar width=0.8cm,
    width=10cm, height=6cm,
    enlarge x limits=0.2,
    ymin=0,
    ylabel={Number of Studies},
    symbolic x coords={
      2023,
      2024,
      2025,
      2025*
    },
    xtick={2023, 2024, 2025, 2025*},
    nodes near coords align={vertical},
    axis x line*=bottom,
    axis y line*=left,
    ymajorgrids=true,
    grid style={dotted, gray!50},
    xticklabel style={align=center},
  ]
    \addplot[
      fill=customblue,
      draw=none,
      bar shift=0pt,
      nodes near coords={
        \pgfmathfloattofixed{\pgfplotspointmeta}%
        \pgfmathtruncatemacro{\Count}{\pgfmathresult}%
        \pgfmathparse{100*\Count/45}%
        \Count\ (\pgfmathprintnumber[fixed,precision=0]{\pgfmathresult}\%)
      }
    ] coordinates {
      (2023,8)
      (2024,20)
      (2025,17)
    };
    \addplot[
      fill=customblue!50,
      draw=none,
      bar shift=0pt,
      nodes near coords={
        \pgfmathfloattofixed{\pgfplotspointmeta}%
        \pgfmathtruncatemacro{\Count}{\pgfmathresult}%
        \Count\
      }
    ] coordinates {
      (2025*,34)
    };
  \end{axis}
\end{tikzpicture}
\caption{Publication years of the included primary studies. For 2025, only publications from the first half of the year were considered. 2025* represents a linear extrapolation for the full year.}
\label{fig:study_years}
\end{figure}

\paragraph{Publication Year}
\autoref{fig:study_years} shows the distribution of the 45 included primary studies by publication year. The study corpus comprises 8 publications from 2023 and 20 publications from 2024. For 2025, 17 studies were included. Due to the defined study period, this value refers exclusively to publications up to and including June 30, 2025. For better contextualization, an extrapolation (2025*) is also shown, which doubles the half-year value.

\paragraph{Publication Type and Channels}
A total of 33 of the 45 studies were published as conference papers (73\,\%), while 12 appeared as journal articles (27\,\%).

Among publishers, IEEE (23) and ACM (12) were most frequently represented, followed by Springer (4). Individual publications also appeared with Elsevier\footnote{\url{https://www.sciencedirect.com}}, Wiley\footnote{\url{https://onlinelibrary.wiley.com}}, and MDPI\footnote{\url{https://www.mdpi.com}}.

The conference papers were distributed across several established SE conferences, including ICSE (3), MSR (2), and CSEE\&T (2). Individual publications also appear at ASE, RE, ICST, and CHASE. Occasionally, publications were also found at HCI-related conferences, including CHI and UIST.

\subsubsection{Subject Areas}
The thematic classification of the studies was guided by the definitions of the \gls{swebok} \cite{Washizaki2024}. On this basis, six categories emerged from the study corpus. Each publication was assigned to the category that best reflected its primary focus.

The category Software Testing \& \gls{qa} encompasses, beyond classical testing activities, code reviews, automated detection of defects in artifacts, and the assessment of quality attributes such as usability in the context of \gls{ux} testing. \gls{se} Education includes studies that centrally address both learning and assessment processes in the context of \gls{se}. Software Management groups studies whose focus lies on the planning and management of software projects, such as project planning, effort estimation, or \gls{llm} support in agile software development.

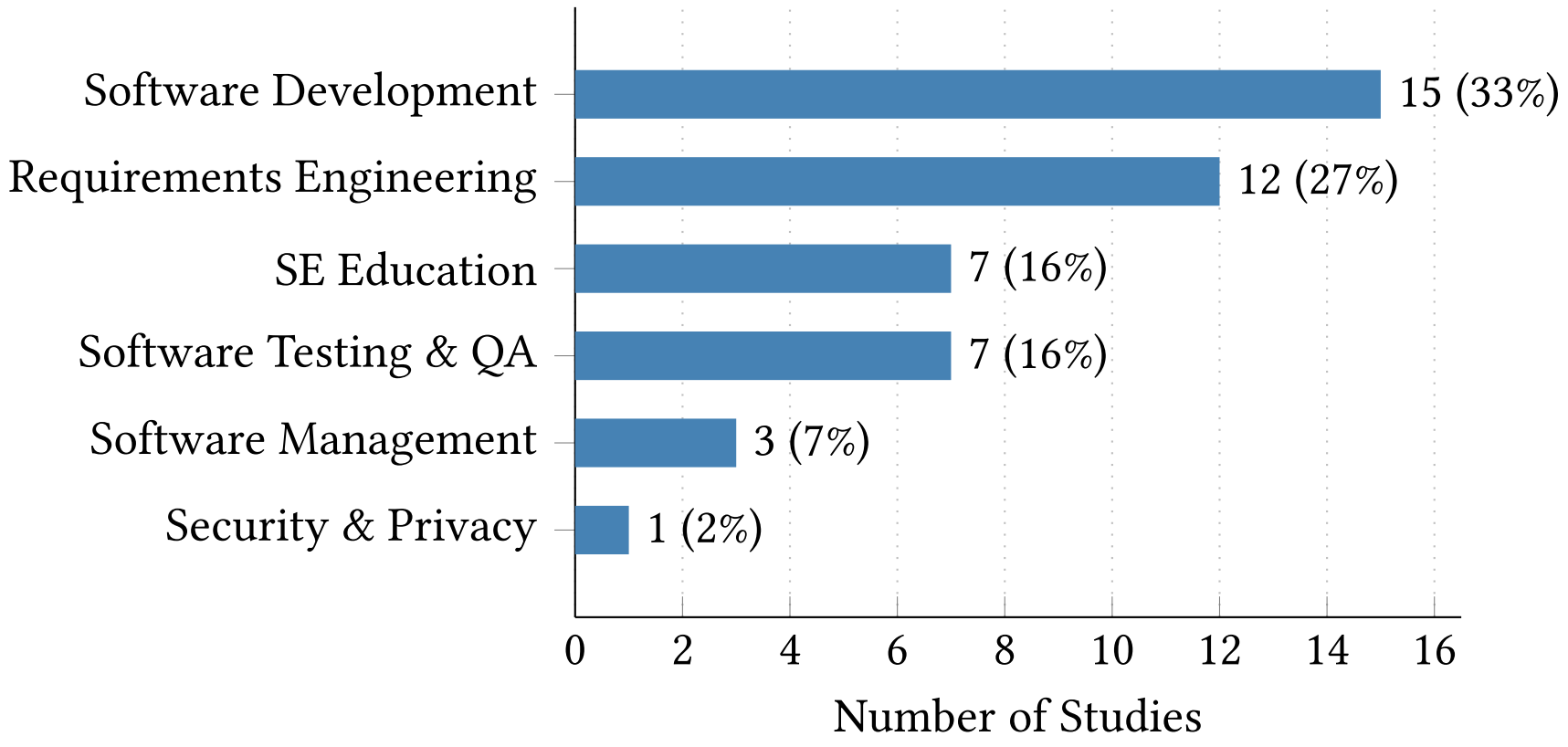
\begin{figure}[htbp]
\centering
\begin{tikzpicture}
  \begin{axis}[
    xbar,
    width=8cm, height=6cm,
    enlarge y limits=0.2,
    xmin=0,
    xlabel={Number of Studies},
    symbolic y coords={
      Security \& Privacy,
      Software Management,
      Software Testing \& QA,
      SE Education,
      Requirements Engineering,
      Software Development
    },
    ytick=data,
    yticklabel style={align=right},
    nodes near coords={
      \pgfmathfloattofixed{\pgfplotspointmeta}%
      \pgfmathtruncatemacro{\Count}{\pgfmathresult}%
      \pgfmathparse{100*\Count/45}%
      \Count\ (\pgfmathprintnumber[fixed,precision=0]{\pgfmathresult}\%)
    },
    nodes near coords align={horizontal},
    axis x line*=bottom,
    axis y line*=left,
    xmajorgrids=true,
    grid style={dotted, gray!50},
  ]
    \addplot[
      fill=customblue,
      draw=none
    ] coordinates {
      (1,Security \& Privacy)
      (3,Software Management)
      (7,Software Testing \& QA)
      (7,SE Education)
      (12,Requirements Engineering)
      (15,Software Development)
    };
  \end{axis}
\end{tikzpicture}
\caption{Distribution of subject areas in the study corpus. The classification follows the \gls{swebok} \cite{Washizaki2024}.}
\label{fig:study_domains}
\end{figure}

As \autoref{fig:study_domains} shows, the largest share falls on Software Development (15), followed by Requirements Engineering (12). Software Testing \& \gls{qa} and \gls{se} Education were each represented with 7 studies. Software Management is less frequently addressed (3). Security \& Privacy (1) represents a special case; a separate category was created to highlight this clearly delineated thematic focus.

\subsection{Quality Assessment}
\label{sec:quality_assessment}
This section summarizes the results of the quality assessment of the included primary studies. In addition to the fulfillment of individual criteria, a quality score normalized for inapplicable criteria is examined.

\subsubsection{Fulfillment of Quality Criteria}
Overall, the corpus exhibits high methodological quality: 29 of 45 (64\,\%) studies achieve the highest quality score, and 37 of 45 (82\,\%) after normalization. Most quality criteria (cf.\ \autoref{tab:quality_criteria}) were met almost consistently across the corpus, with the notable exceptions of Q5, met by 33 of 45 (73\,\%) studies, and Q9, met by 38 of 45 (84\,\%) studies.

\subsubsection{Normalized Quality Score}
The deviation for Q5 arises because, in studies without recruitment, criterion Q5 is not applicable and is therefore scored with 0 points. This primarily affects benchmark studies. To improve comparability, a normalized score was therefore calculated according to \autoref{eq:normalization_formula}, where $n_{\text{met}}$ denotes the number of criteria rated as met, $n_{\text{n/a}}$ the number of criteria rated as not applicable, and $11$ the total number of quality criteria.

\begin{equation}
\label{eq:normalization_formula}
  S_{\text{norm}} = \frac{n_{\text{met}}}{11 - n_{\text{n/a}}} \cdot 11
\end{equation}

After normalization, the gap previously visible for benchmark studies (baseline 9.92, normalized 10.63) closes substantially, and all five objective categories settle at a comparably high level between 10.6 and 11.0.

The deviation for Q9, by contrast, is explained by insufficient or absent consideration of potential biases. Accordingly, Q9 was not adjusted separately; normalization serves exclusively to compensate for inapplicable criteria.

\subsection{Application of the Reference Model}
\label{sec:reference_model_application}
In this section, the study corpus is analyzed along the decisions and information flows described in the reference model by \citeauthor{Schneider2025} \cite{Schneider2025}. The analysis follows the sequence outlined in the original work, proceeding from the objective through the \glspl{llm} employed, task design, and analysis methods to the comparison approach and reported interpretations.

\subsubsection{Objectives}
The classification of objectives followed the categories identified by \citeauthor{Schneider2025} \cite{Schneider2025} for comparing \glspl{llm} and humans: \textit{Feasibility}, \textit{Quality criterion}, and \textit{Replacement}. The term Quality criterion used by \citeauthor{Schneider2025} was interpreted in this work as Benchmark, making explicit that a comparison against a reference, such as a gold standard or ground truth, typically takes place.

The objective categories were extended to include Comparison, Augmentation, and Tool-Evaluation. Comparison denotes a direct comparison between \glspl{llm} and humans based on the same or comparable tasks. Augmentation covers studies in which humans with and without \gls{llm} support were contrasted to examine the effect of the support. Tool-Evaluation groups studies in which the benefit of a specific, often self-developed \gls{llm}-based tool is the primary focus, such as a plugin or an automated evaluation system.

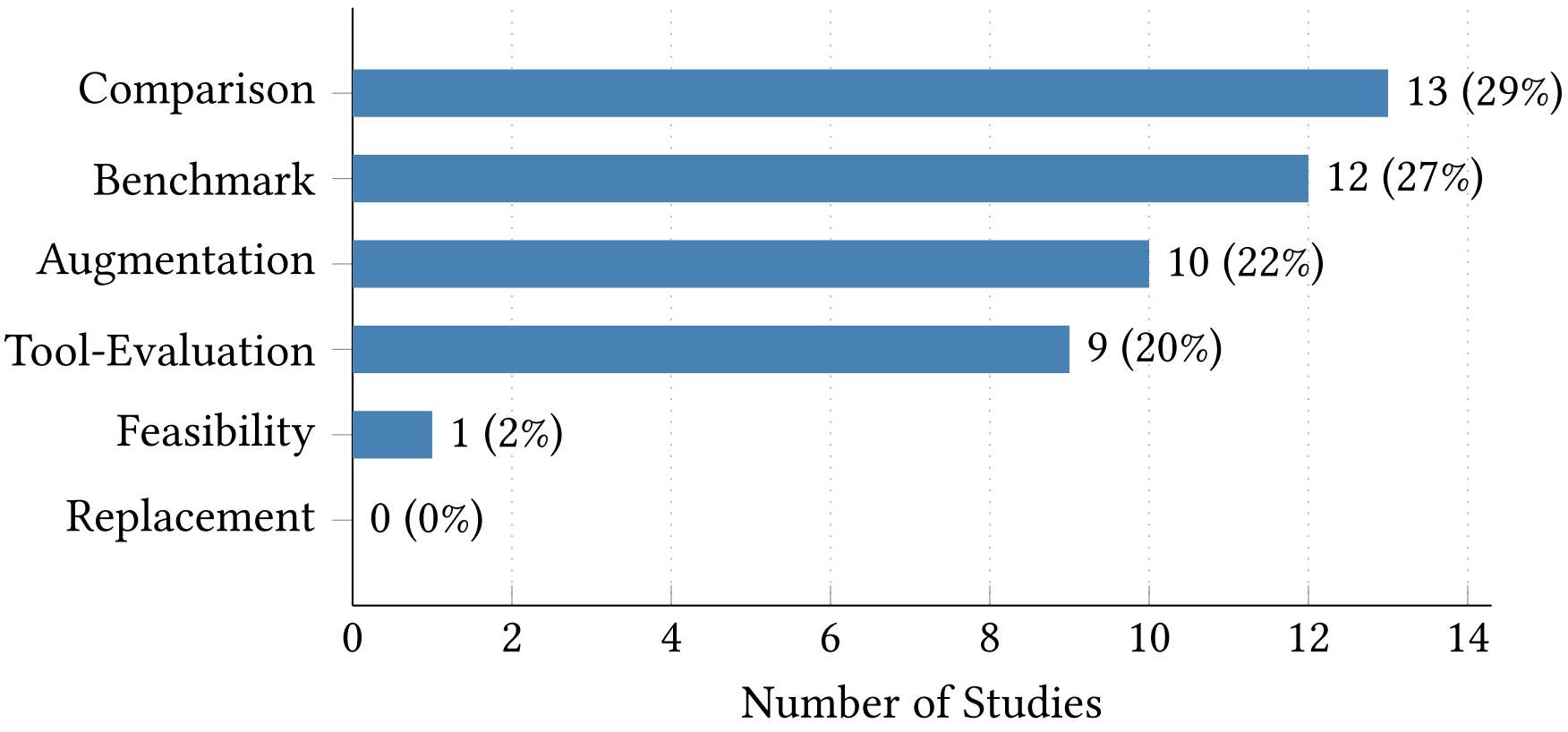
\begin{figure}[htbp]
\centering
\begin{tikzpicture}
  \begin{axis}[
    xbar,
    width=10cm, height=6cm,
    enlarge y limits=0.2,
    xmin=0,
    xlabel={Number of Studies},
    symbolic y coords={
      Replacement,
      Feasibility,
      Tool-Evaluation,
      Augmentation,
      Benchmark,
      Comparison
    },
    ytick=data,
    yticklabel style={align=right},
    nodes near coords={
      \pgfmathfloattofixed{\pgfplotspointmeta}%
      \pgfmathtruncatemacro{\Count}{\pgfmathresult}%
      \pgfmathparse{100*\Count/45}%
      \Count\ (\pgfmathprintnumber[fixed,precision=0]{\pgfmathresult}\%)
    },
    nodes near coords align={horizontal},
    axis x line*=bottom,
    axis y line*=left,
    xmajorgrids=true,
    grid style={dotted, gray!50},
  ]
    \addplot[
      fill=customblue,
      draw=none
    ] coordinates {
      (0,Replacement)
      (1,Feasibility)
      (9,Tool-Evaluation)
      (10,Augmentation)
      (12,Benchmark)
      (13,Comparison)
    };
  \end{axis}
\end{tikzpicture}
\caption{Distribution of objective categories in the study corpus. The classification follows \citeauthor{Schneider2025} \cite{Schneider2025}, extended with additional objectives.}
\label{fig:study_objectives}
\end{figure}

\autoref{fig:study_objectives} shows the frequency distribution of the six objective categories. Comparison (13) and Benchmark (12) were assigned most frequently, followed by Augmentation (10) and Tool-Evaluation (9). Feasibility was assigned to only one study (1). None of the included studies explicitly formulates the goal of replacing humans with \glspl{llm} (0).

\subsubsection{LLM Models}
This section provides an overview of the \glspl{llm} examined in the primary studies and the precision of the model specifications. \autoref{sec:models_used} first examines the frequency distribution, while \autoref{sec:llm_version_information} summarizes how the reported model versions vary in their level of detail.

\begin{figure}[htb]
\centering
\begin{tikzpicture}
  \begin{axis}[
    xbar,
    width=8cm, height=12cm,
    enlarge y limits=0.1,
    xmin=0,
    xlabel={Number of Studies},
    symbolic y coords={
      Other,
      GitHub Copilot,
      GPT-4o-mini,
      Artigenz-Coder,
      GPT-3/Codex,
      Gemini,
      Mixtral,
      DeepSeek,
      {ChatGPT (no version)},
      Claude,
      Llama,
      GPT-4o,
      GPT-3.5,
      GPT-4
    },
    ytick=data,
    yticklabel style={align=right},
    nodes near coords={
      \pgfmathfloattofixed{\pgfplotspointmeta}%
      \pgfmathtruncatemacro{\Count}{\pgfmathresult}%
      \pgfmathparse{100*\Count/45}%
      \Count\ (\pgfmathprintnumber[fixed,precision=0]{\pgfmathresult}\%)
    },
    nodes near coords align={horizontal},
    axis x line*=bottom,
    axis y line*=left,
    xmajorgrids=true,
    grid style={dotted, gray!50},
  ]
    \addplot[
      fill=customblue,
      draw=none
    ] coordinates {
      (15,Other)
      (2,GitHub Copilot)
      (2,GPT-4o-mini)
      (2,Artigenz-Coder)
      (3,GPT-3/Codex)
      (3,Gemini)
      (3,Mixtral)
      (3,DeepSeek)
      (4,{ChatGPT (no version)})
      (4,Claude)
      (5,Llama)
      (5,GPT-4o)
      (17,GPT-3.5)
      (22,GPT-4)
    };
  \end{axis}
\end{tikzpicture}
\caption{Use of \glspl{llm} across the primary studies. Models used in at least two studies were shown. \enquote{Other} groups models that appear in only a single study. Multiple \glspl{llm} per study are possible.}
\label{fig:study_llm}
\end{figure}
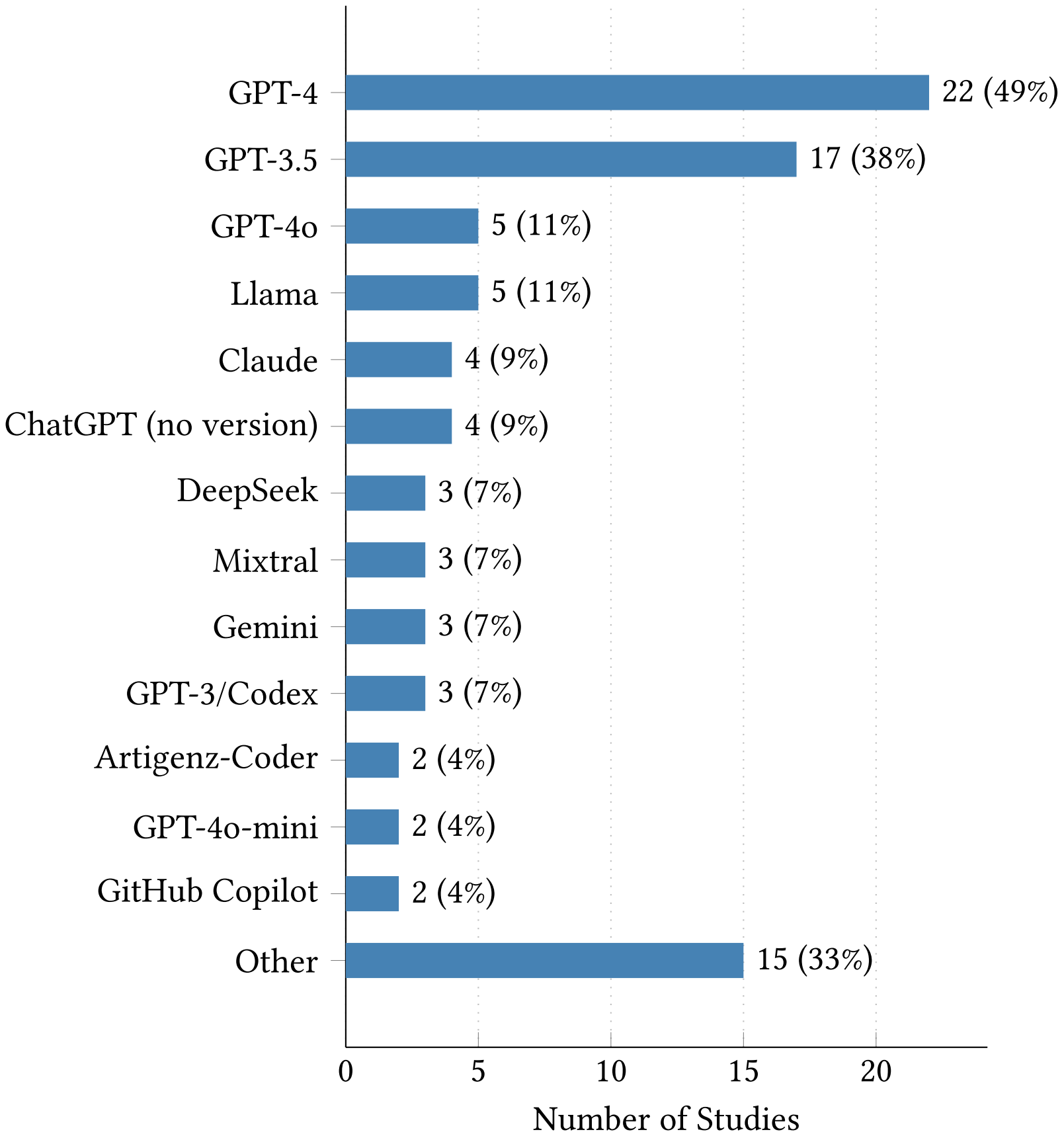

\paragraph{Models Used}
\label{sec:models_used}
\autoref{fig:study_llm} shows which \glspl{llm} were used in the study corpus. The distribution is clearly dominated by the GPT model family from OpenAI\footnote{\url{https://openai.com}}, with 42 of the 45 (93\,\%) included studies using at least one GPT model, e.g., GPT-3.5 or GPT-4. GPT-4 and GPT-3.5 were used most frequently; GPT-4o and GPT-4o-mini also appear in individual studies. Some studies rely on GPT-based tools, such as GitHub Copilot or AugGPT \cite{MoradiDakhel2023,Zheng2025}.

Beyond OpenAI, other model families were also examined repeatedly, particularly Llama and Claude. Additional models such as DeepSeek, Mixtral, and Gemini appear less frequently but were included as comparison models in several studies. A variety of further models appear in only individual studies and were grouped under \enquote{Other}. Overall, the distribution shows a strong concentration on a few popular, predominantly proprietary models, alongside broad model diversity in the periphery.

Regarding the number of models examined per study, 28 studies (62\,\%) use a single model, predominantly from the GPT family; 9 studies (20\,\%) compare two models, and 8 studies (18\,\%) consider three or more.

On average, 2.0 models were examined per study. A clear outlier is the work by \citeauthor{Huang2024} \cite{Huang2024}, which examines 16 models, the largest number in the corpus. A complete overview of the \glspl{llm} examined in the study corpus is provided in our supplementary materials (cf.\ \autoref{sec:supplementary_materials}).

\paragraph{\gls{llm} Version Information}
\label{sec:llm_version_information}
Reporting on the models used varies considerably across the study corpus. In some cases, only the product or platform name is mentioned, e.g., ChatGPT\footnote{\url{https://chatgpt.com}}, with no indication of the underlying model family \cite{Shi2024}.

More frequently, the primary studies specify at least the model family, for instance through designations such as GPT-4 or GPT-3.5 \cite{Aljohani2025}. Beyond that, some studies identify and report variants within a model family, such as GPT-4-Turbo or GPT-4o \cite{Seifert2024}.

An even more precise form of reporting is used by studies that provide specific API model identifiers, e.g., gpt-4-0125-preview or gpt-3.5-turbo-0613 \cite{Hou2024}. In isolated cases, version dates of the ChatGPT web version were also reported, e.g., February~9 \cite{Ronanki2023}.

Finally, some studies report a model with its parameter count, such as Artigenz-Coder-DS-6.7B, Mixtral-8x7B, or Llama3-8B \cite{Huang2024,Li2024}, or a unique model identifier such as CalmeRys-78B-Orpo-v0.1 \cite{Fischer2025} that resolves to exactly one model. Overall, the range thus extends from general product names to unambiguous model and version specifications that facilitate subsequent reproducibility and comparability.

\begin{table}[ht]
\caption{Forms of \gls{llm} model reporting observed in the study corpus.}
\label{tab:llm_reporting_styles}
\centering
\begin{tabular}{p{0.40\linewidth} p{0.53\linewidth}}
\toprule
Type & Example \\
\midrule
Product/Platform name & ChatGPT, GitHub Copilot \\
Model family & GPT-4 \\
Variant & GPT-4-Turbo \\
API model identifier & gpt-4-0125-preview \\
Version date & February~9 \\
Parameter count & Mixtral-8x7B \\
Unique model identifier & CalmeRys-78B-Orpo-v0.1 \\
\bottomrule
\end{tabular}
\end{table}

\subsubsection{Task Analysis}

\begin{figure}[htbp]
\centering
\begin{tikzpicture}
  \begin{axis}[
    xbar,
    width=9.5cm, height=5cm,
    enlarge y limits=0.2,
    xmin=0,
    xlabel={Number of Studies},
    symbolic y coords={
      Not applicable,
      Different,
      Limited,
      Similar,
      Identical
    },
    ytick=data,
    yticklabel style={align=right},
    nodes near coords={
      \pgfmathfloattofixed{\pgfplotspointmeta}%
      \pgfmathtruncatemacro{\Count}{\pgfmathresult}%
      \pgfmathparse{100*\Count/45}%
      \Count\ (\pgfmathprintnumber[fixed,precision=0]{\pgfmathresult}\%)
    },
    nodes near coords align={horizontal},
    axis x line*=bottom,
    axis y line*=left,
    xmajorgrids=true,
    grid style={dotted, gray!50},
  ]
    \addplot[
      fill=customblue,
      draw=none
    ] coordinates {
      (9,Not applicable)
      (1,Different)
      (4,Limited)
      (4,Similar)
      (27,Identical)
    };
  \end{axis}
\end{tikzpicture}
\caption{Comparability of task design between \glspl{llm} and humans in the study corpus.}
\label{fig:study_tasks}
\end{figure}
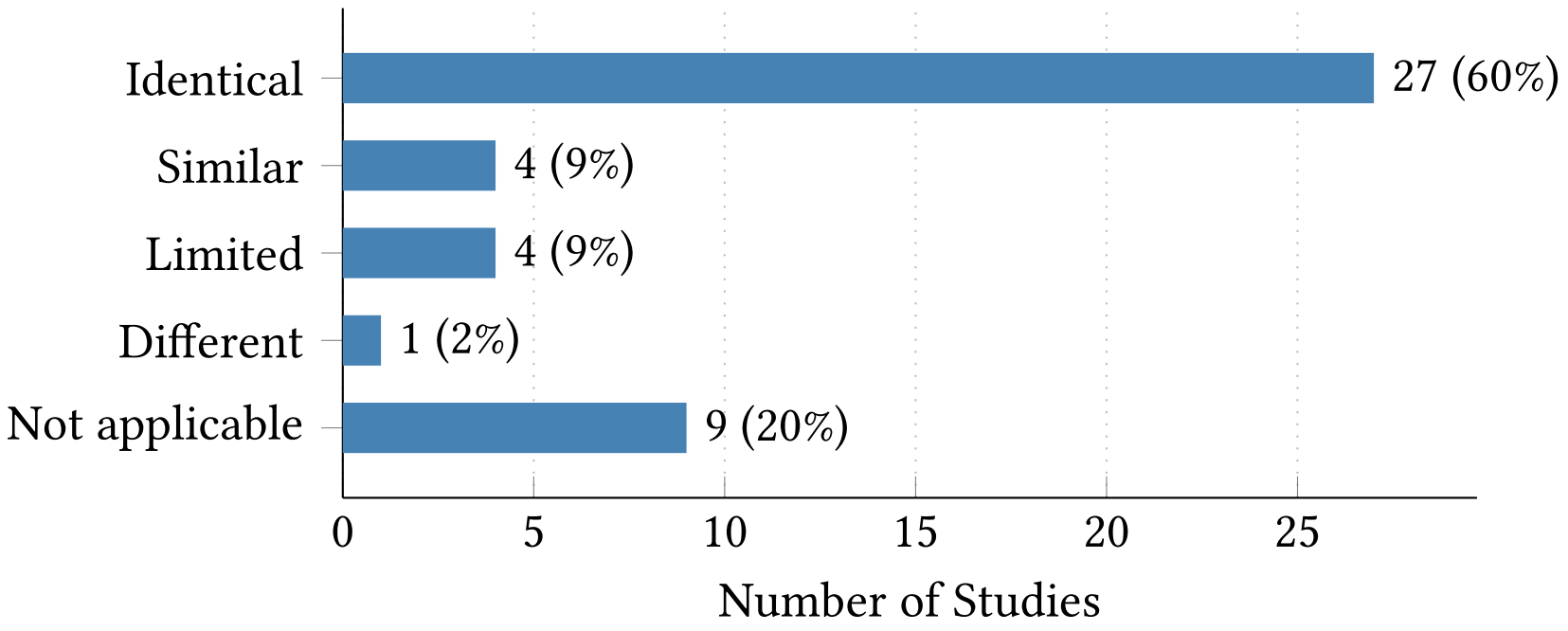

The task analysis examines the extent to which tasks were designed to be comparable for \glspl{llm} and humans. Five categories were formed, differentiated by the degree of content overlap and the contextual conditions. The distribution of studies across the five categories is shown in \autoref{fig:study_tasks}.

In the \enquote{Identical} category (27), \glspl{llm} and humans received the same task. Minor deviations, such as extended prompting techniques for \glspl{llm} or the use of an \gls{llm} instead of a web search, were tolerated as long as the core task remained unchanged.

\enquote{Similar} (4) denotes cases in which the tasks were related in content but differed in formulation, scope, or execution.

\enquote{Limited} (4) was assigned when human reference data originated from other studies or were collected under different conditions, resulting in limited comparability.

Only one study reported entirely different tasks for \glspl{llm} and humans and thus falls into the \enquote{Different} category (1).

\enquote{Not applicable} (9) describes studies without recruited human participants, in which \gls{llm} performance was instead compared against references such as gold standards, ground truth, or artifacts from open-source projects.

\subsubsection{Analysis Methods and Metrics}
\begin{figure}[htb]
\centering
\begin{tikzpicture}
  \begin{axis}[
    xbar,
    width=8cm, height=9.5cm,
    enlarge y limits=0.1,
    xmin=0,
    xlabel={Number of Studies},
    symbolic y coords={
      Reference-based Metrics,
      Similarity Metrics,
      Code Metrics,
      Inter-rater Reliability,
      Classification Metrics,
      Test Metrics,
      Efficiency \& Performance,
      Reference Solutions,
      Descriptive,
      Human Factors \& Ratings
    },
    ytick=data,
    yticklabel style={align=right},
    nodes near coords={
      \pgfmathfloattofixed{\pgfplotspointmeta}%
      \pgfmathtruncatemacro{\Count}{\pgfmathresult}%
      \pgfmathparse{100*\Count/45}%
      \Count\ (\pgfmathprintnumber[fixed,precision=0]{\pgfmathresult}\%)
    },
    nodes near coords align={horizontal},
    axis x line*=bottom,
    axis y line*=left,
    xmajorgrids=true,
    grid style={dotted, gray!50},
  ]
    \addplot[
      fill=customblue,
      draw=none
    ] coordinates {
      (2,Reference-based Metrics)
      (4,Similarity Metrics)
      (8,Code Metrics)
      (8,Inter-rater Reliability)
      (11,Classification Metrics)
      (13,Test Metrics)
      (14,Efficiency \& Performance)
      (17,Reference Solutions)
      (22,Descriptive)
      (23,Human Factors \& Ratings)
    };
  \end{axis}
\end{tikzpicture}
\caption{Distribution of the ten analysis categories in the study corpus. Multiple assignments per study were possible.}
\label{fig:study_analysis}
\end{figure}
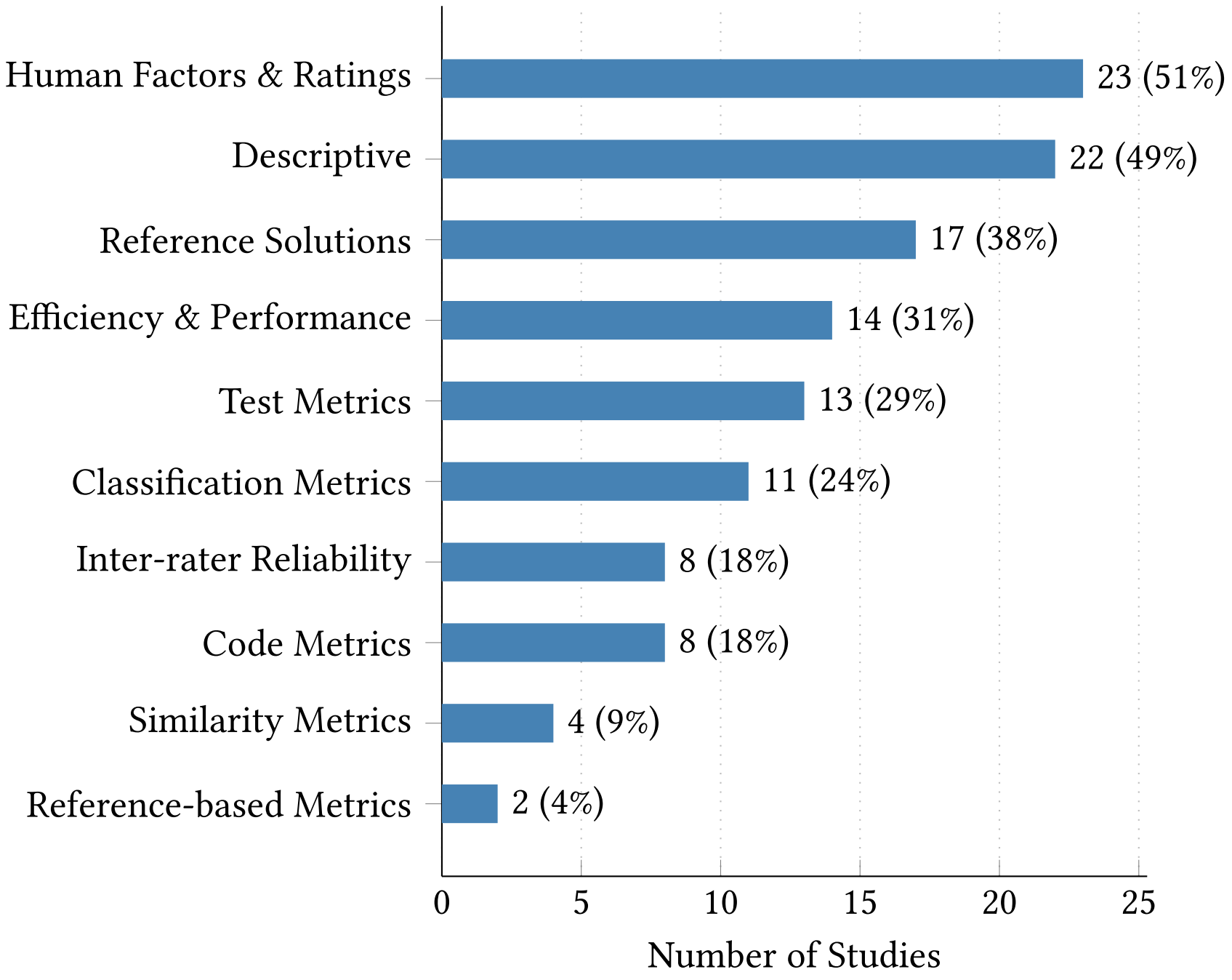

The analysis methods and metrics examined were classified into ten categories. Because many studies combine multiple methods, multiple assignments are possible. \autoref{fig:study_analysis} shows the distribution across the study corpus. The most frequent categories were \enquote{Human Factors \& Ratings} (23) and \enquote{Descriptive} (22), followed by \enquote{Reference Solutions} (17). \autoref{tab:analysis_methods} lists the most frequently used methods, which primarily include Likert scales (11), Precision (8), and Recall (8).

\begin{table}[ht]
\caption{Selection of the most frequently used analysis methods and their assignment to categories. Multiple assignments per study are possible.}
\label{tab:analysis_methods}
\begin{tabularx}{\textwidth}{XXr}
\toprule
Analysis Method            & Category                  & Studies \\
\midrule
Likert scale               & Human Factors \& Ratings  & 11 (\pgfmathparse{int(round(100*11/45))}\pgfmathresult\%) \\
Precision                  & Classification Metrics    & 8 (\pgfmathparse{int(round(100*8/45))}\pgfmathresult\%) \\
Recall                     & Classification Metrics    & 8 (\pgfmathparse{int(round(100*8/45))}\pgfmathresult\%) \\
F1-Score                   & Classification Metrics    & 5 (\pgfmathparse{int(round(100*5/45))}\pgfmathresult\%) \\
Confusion matrix           & Classification Metrics    & 5 (\pgfmathparse{int(round(100*5/45))}\pgfmathresult\%) \\
\gls{nasatlx}              & Human Factors \& Ratings  & 5 (\pgfmathparse{int(round(100*5/45))}\pgfmathresult\%) \\
Accuracy                   & Classification Metrics    & 4 (\pgfmathparse{int(round(100*4/45))}\pgfmathresult\%) \\
Cyclomatic Complexity      & Code Metrics              & 4 (\pgfmathparse{int(round(100*4/45))}\pgfmathresult\%) \\
Consensus (discussion)     & Inter-rater Reliability   & 4 (\pgfmathparse{int(round(100*4/45))}\pgfmathresult\%) \\
Runtime                    & Efficiency \& Performance & 4 (\pgfmathparse{int(round(100*4/45))}\pgfmathresult\%) \\
Memory usage               & Efficiency \& Performance & 4 (\pgfmathparse{int(round(100*4/45))}\pgfmathresult\%) \\
\bottomrule
\end{tabularx}
\end{table}

\enquote{Human Factors \& Ratings} encompasses subjective measures related to aspects such as usability, \gls{ux}, attention, as well as acceptance and trust, e.g., according to the \gls{tam}. These were frequently collected using Likert scales or instruments such as \gls{nasatlx}~\cite{nasatlx}. Due to the close interrelation, a clear separation is difficult, and both aspects are therefore analyzed jointly here.

The \enquote{Descriptive} category includes basic statistical analyses, such as frequencies, means, standard deviations, percentiles, and ranks, which often serve as a basis for further comparisons. \enquote{Reference Solutions} covers studies that define a comparison basis, such as a gold standard, ground truth, or oracle.

Technical measures such as runtime, memory usage, energy consumption, or FLOPs belong to the \enquote{Efficiency \& Performance} category. Functional correctness is captured under \enquote{Test Metrics} through test coverage or passed test cases. Confusion matrices, accuracy, precision, recall, and F1 score were grouped under \enquote{Classification Metrics}.

Measures of agreement between raters, such as Cohen's Kappa and Fleiss' Kappa, were assigned to the \enquote{Inter-rater Reliability} category; consensus building through discussions also falls into this category. The \enquote{Code Metrics} category captures structural code properties such as lines of code, cyclomatic complexity, or code smells. \enquote{Similarity Metrics} includes cosine similarity, cosine distance, and embedding-based approaches. Less frequently used were \enquote{Reference-based Evaluation Metrics} such as \gls{bleu} \cite{Papineni2002}, \gls{rouge} \cite{Lin2004}, and \gls{meteor} \cite{Banerjee2005}, as well as CodeBLEU~\cite{ren2020codebleumethodautomaticevaluation} and Brevity Penalty, which measure similarity to references.

\subsubsection{Comparison Methods}
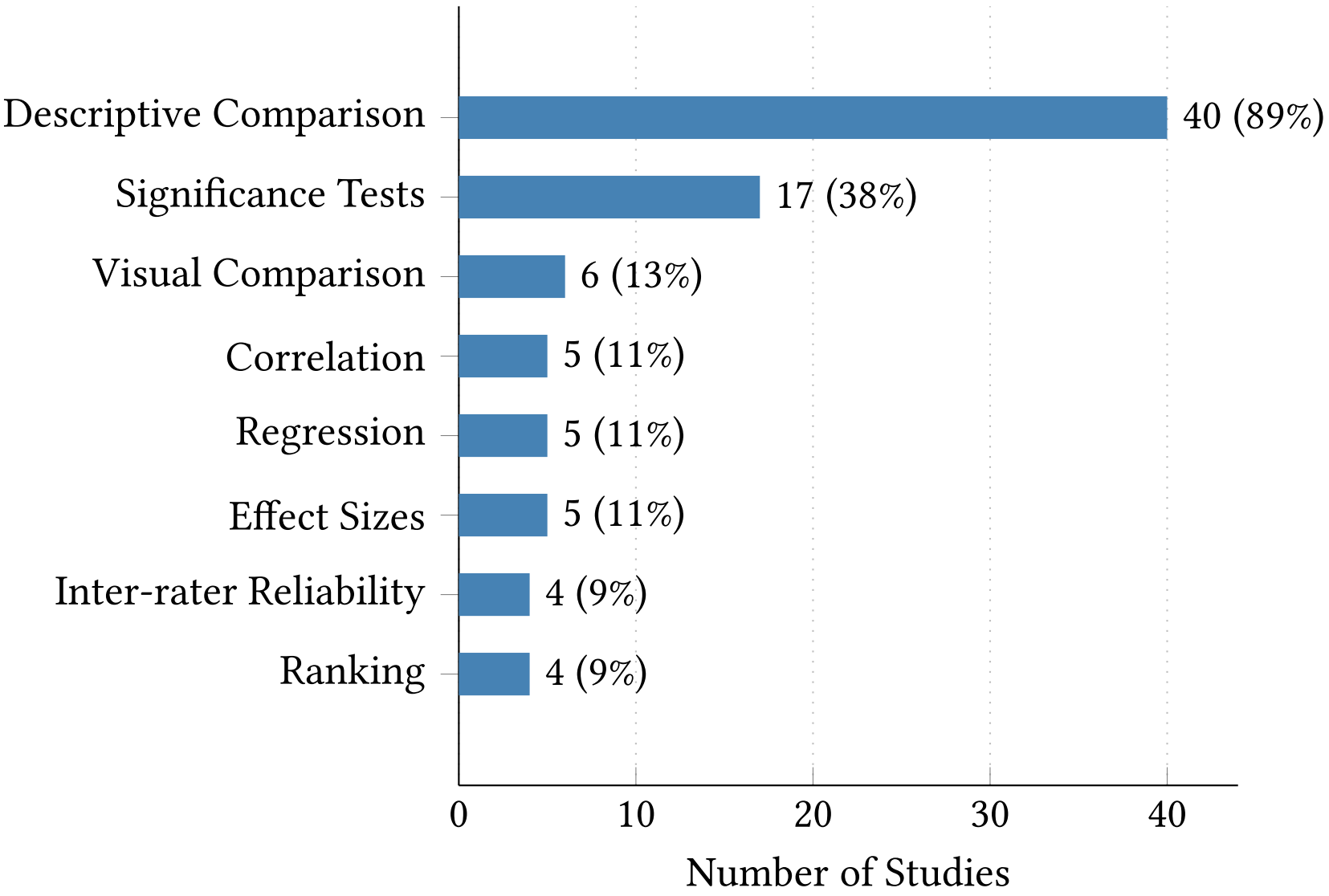
\begin{figure}[htbp]
\centering
\begin{tikzpicture}
  \begin{axis}[
    xbar,
    width=8cm, height=8cm,
    enlarge y limits=0.2,
    xmin=0,
    xlabel={Number of Studies},
    symbolic y coords={
      Ranking,
      Inter-rater Reliability,
      Effect Sizes,
      Regression,
      Correlation,
      Visual Comparison,
      Significance Tests,
      Descriptive Comparison
    },
    ytick=data,
    yticklabel style={align=right},
    nodes near coords={
      \pgfmathfloattofixed{\pgfplotspointmeta}%
      \pgfmathtruncatemacro{\Count}{\pgfmathresult}%
      \pgfmathparse{100*\Count/45}%
      \Count\ (\pgfmathprintnumber[fixed,precision=0]{\pgfmathresult}\%)
    },
    nodes near coords align={horizontal},
    axis x line*=bottom,
    axis y line*=left,
    xmajorgrids=true,
    grid style={dotted, gray!50},
  ]
    \addplot[
      fill=customblue,
      draw=none
    ] coordinates {
      (40,Descriptive Comparison)
      (17,Significance Tests)
      (6,Visual Comparison)
      (5,Correlation)
      (5,Regression)
      (5,Effect Sizes)
      (4,Inter-rater Reliability)
      (4,Ranking)
    };
  \end{axis}
\end{tikzpicture}
\caption{Adoption of the eight comparison categories across the study corpus. Multiple assignments per study were possible; within each category, each study is counted at most once.}
\label{fig:study_comparison_method}
\end{figure}

This section provides an overview of the methods used to compare the measurement results of \glspl{llm} and humans in the study corpus. The reported comparison methods were classified into eight categories. Because many studies combine multiple methods, multiple assignments are possible. Within a category, however, each study is counted at most once, even when multiple methods from the same category were used. \autoref{fig:study_comparison_method} shows the distribution of the categories.

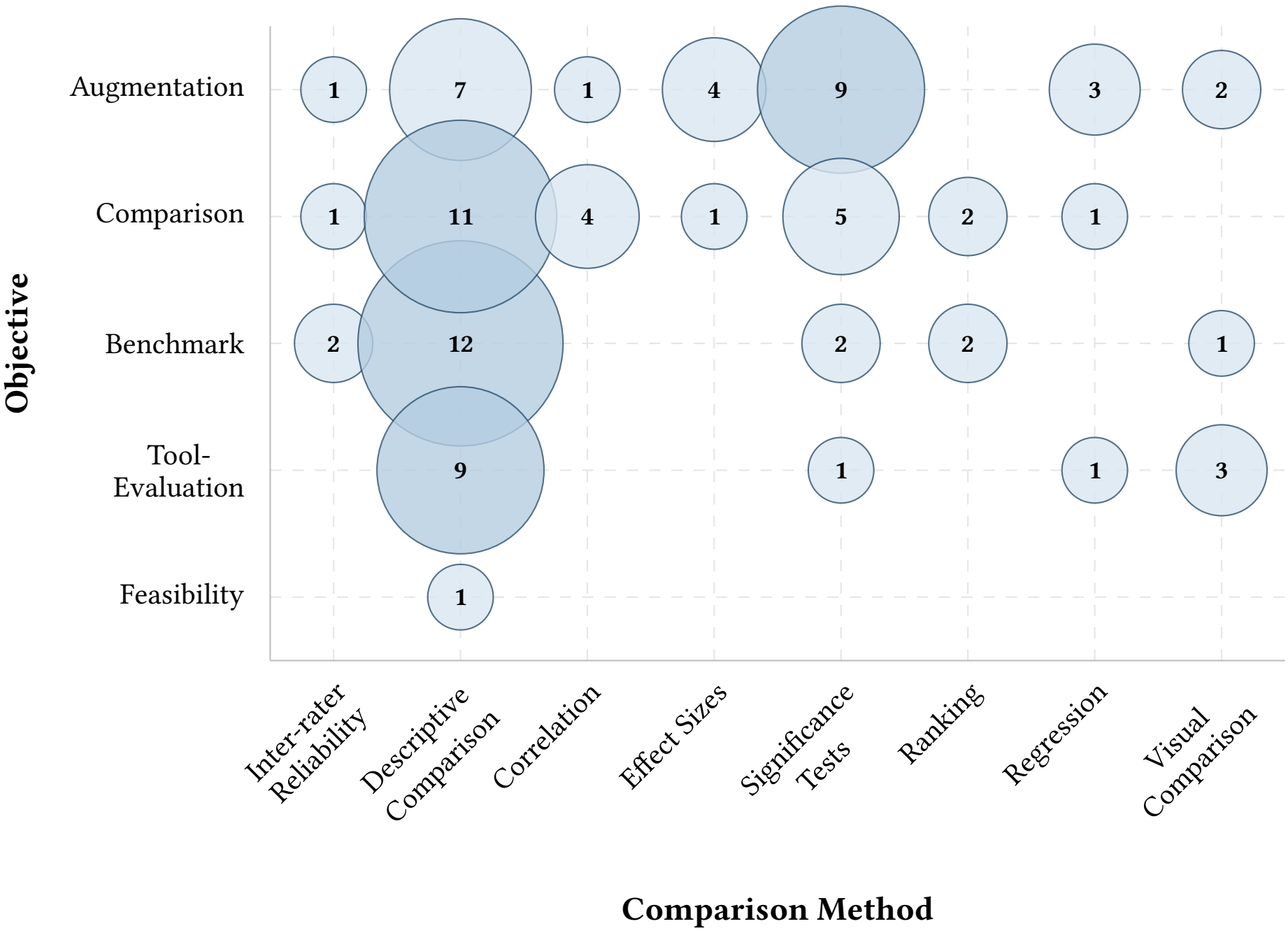
\begin{figure}[htb]
\centering
\begin{tikzpicture}[
  xscale=1.2,
  yscale=1.2,
  /pgf/number format/1000 sep={}
]
  \draw[gray!20, dashed] (0.5, 0.5) grid (8.5, 5.5);
  \foreach \x/\label in {
    1/\shortstack{Inter-rater\\Reliability},
    2/\shortstack{Descriptive\\Comparison},
    3/Correlation,
    4/Effect Sizes,
    5/\shortstack{Significance\\Tests},
    6/Ranking,
    7/Regression,
    8/\shortstack{Visual\\Comparison}
  } {
    \node[rotate=45, anchor=north east, font=\footnotesize] at (\x, 0.5) {\label};
  }
  \foreach \y/\label in {
    1/Feasibility,
    2/\shortstack{Tool-\\Evaluation},
    3/Benchmark,
    4/Comparison,
    5/Augmentation
  } {
    \node[anchor=east, font=\footnotesize] at (0.4, \y) {\label};
  }
  \draw[gray!50] (0.5, 0.5) -- (8.5, 0.5);
  \draw[gray!50] (0.5, 0.5) -- (0.5, 5.5);
  \node[anchor=north, font=\small\bfseries, yshift=-1.5cm] at (4.5, 0) {Comparison Method};
  \node[rotate=90, anchor=south, font=\small\bfseries, yshift=1.5cm] at (0, 3) {Objective};
  \tikzset{
    bubble/.style={
      circle,
      draw=customblue!60!black,
      fill=customblue!20,
      opacity=0.8,
      text opacity=1,
      inner sep=0pt,
      font=\bfseries\scriptsize,
      align=center
    }
  }
  \newcommand{\Bubble}[3]{%
    \pgfmathsetlengthmacro{\BubSize}{0.5cm + (#3)*0.12cm}%
    \node[bubble, minimum size=\BubSize] at (#1,#2) {#3};%
  }
  \newcommand{\BubbleHi}[3]{%
    \pgfmathsetlengthmacro{\BubSize}{0.5cm + (#3)*0.12cm}%
    \node[bubble, fill=customblue!40, minimum size=\BubSize] at (#1,#2) {#3};%
  }
  \Bubble{1}{5}{1}
  \Bubble{2}{5}{7}
  \Bubble{3}{5}{1}
  \Bubble{4}{5}{4}
  \BubbleHi{5}{5}{9}
  \Bubble{7}{5}{3}
  \Bubble{8}{5}{2}
  \Bubble{1}{3}{2}
  \BubbleHi{2}{3}{12}
  \Bubble{5}{3}{2}
  \Bubble{6}{3}{2}
  \Bubble{8}{3}{1}
  \Bubble{1}{4}{1}
  \BubbleHi{2}{4}{11}
  \Bubble{3}{4}{4}
  \Bubble{4}{4}{1}
  \Bubble{5}{4}{5}
  \Bubble{6}{4}{2}
  \Bubble{7}{4}{1}
  \BubbleHi{2}{2}{9}
  \Bubble{5}{2}{1}
  \Bubble{7}{2}{1}
  \Bubble{8}{2}{3}
  \Bubble{2}{1}{1}
\end{tikzpicture}
\caption{Relationship between objective and comparison methods. Bubble size is proportional to the number of studies in each combination.}
\label{fig:bubble_methods}
\end{figure}

Additionally, the distribution of reported comparison methods across objective categories was examined. \autoref{fig:bubble_methods} shows this distribution, where bubble size is proportional to the number of studies in each combination. Because studies may use multiple comparison methods, multiple mentions were possible.

Descriptive comparisons were observed most frequently, appearing in 40 of 45 studies. In this category, the number of passed test cases, calculated scores, or ratings on Likert scales were directly contrasted. In 19 cases, this was the only comparison method used.

The five studies that did not report explicit, purely descriptive comparisons were characterized by their extensive use of statistical methods \cite{Kekuel2024, Nam2024, Shahriary2025, Tufano2025, Vaishampayan2025}. The study by \citeauthor{Tufano2025} \cite{Tufano2025} exhibited the most methodologically comprehensive statistical analysis not only among these five studies but across the entire study corpus: logistic and linear regression, Cohen's Kappa, Cliff's Delta $(\delta)$, the Shapiro-Wilk test, the Mann-Whitney U test, and Dunn's test with Benjamini-Hochberg correction.

Under \enquote{Significance Tests} (17), Mann-Whitney U tests, Wilcoxon signed-rank tests, ANOVA, and t-tests were grouped alongside post-hoc tests such as the Nemenyi test. In four studies, significance tests were supplemented by correction procedures, mostly Bonferroni correction and in one case Benjamini-Hochberg correction.

The remaining categories occur less frequently. Visual comparisons (6) were conducted, for example, through box plots or scatter plots. \enquote{Correlation} (5) includes Spearman's $\rho$, Pearson correlation, and Kendall's $\tau$. \enquote{Regression} (5) encompasses logistic and linear regression, quasi-Poisson regression, and \gls{emm}. \enquote{Effect Sizes} (5) were reported using Cohen's d or Cliff's Delta $(\delta)$. \enquote{Inter-rater Reliability} (4) is typically determined using Cohen's Kappa or Fleiss' Kappa. \enquote{Ranking} (4) includes ranked lists and \gls{topsis}.

A complete overview of the comparison methods reported in the included primary studies is documented in our supplementary materials (cf.\ \autoref{sec:supplementary_materials}). The most frequently reported methods were the Mann-Whitney U test (6), t-tests (6), and linear regression (4).

\subsubsection{Reported Interpretations}
The interpretation of results in the study corpus predominantly follows a two-stage evaluation process. In the first step, the authors summarize how \glspl{llm} perform relative to humans on the examined tasks. Building on this, where explicitly stated, a statement follows regarding whether and in what form deployment is recommended in the respective context. Central to this is the assessment of whether autonomous use is possible or whether human oversight remains necessary.

\begin{figure}[htbp]
\centering
\begin{tikzpicture}
  \begin{axis}[
    xbar,
    width=10cm, height=4cm,
    enlarge y limits=0.2,
    xmin=0,
    xlabel={Number of Studies},
    symbolic y coords={
      Inferior,
      Comparable,
      Superior,
      Inconsistent
    },
    ytick=data,
    yticklabel style={align=right},
    nodes near coords={
      \pgfmathfloattofixed{\pgfplotspointmeta}%
      \pgfmathtruncatemacro{\Count}{\pgfmathresult}%
      \pgfmathparse{100*\Count/45}%
      \Count\ (\pgfmathprintnumber[fixed,precision=0]{\pgfmathresult}\%)
    },
    nodes near coords align={horizontal},
    axis x line*=bottom,
    axis y line*=left,
    xmajorgrids=true,
    grid style={dotted, gray!50},
  ]
    \addplot[
      fill=customblue,
      draw=none
    ] coordinates {
      (9,Inferior)
      (9,Comparable)
      (12,Superior)
      (15,Inconsistent)
    };
  \end{axis}
\end{tikzpicture}
\caption{Distribution of reported interpretations regarding the relative performance of \glspl{llm} compared to humans.}
\label{fig:study_performance}
\end{figure}
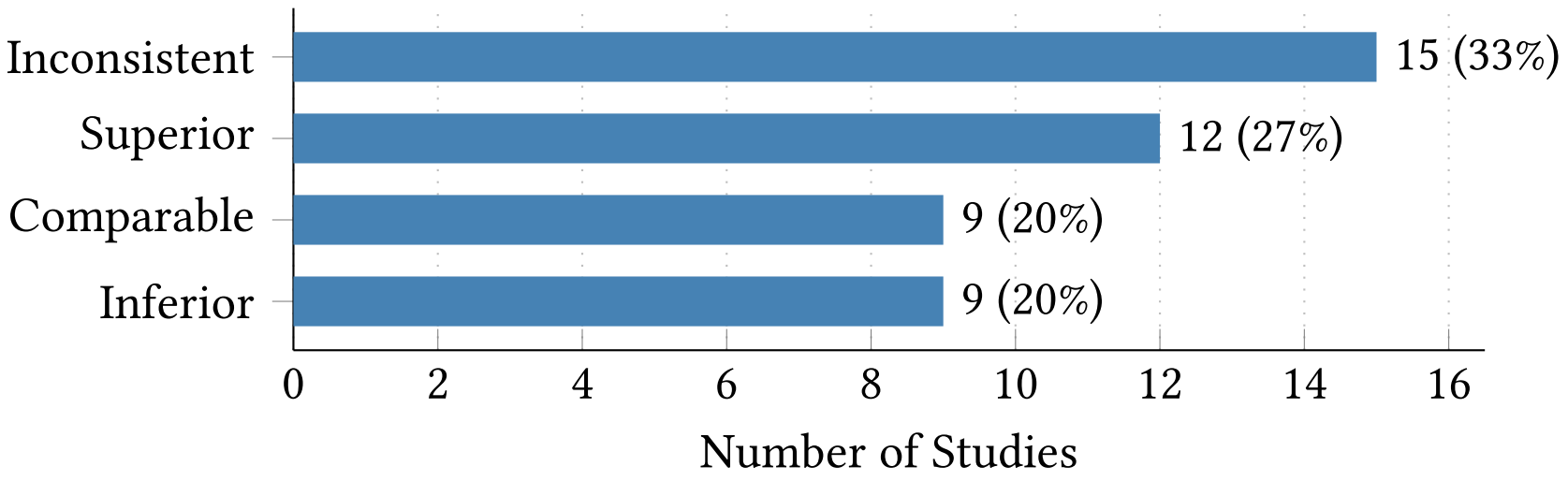

\paragraph{Performance}
Reported performance is understood as the primary studies' conclusion regarding how well \glspl{llm} perform compared to humans on the examined tasks. \autoref{fig:study_performance} shows the distribution across four categories.

\enquote{Superior} and \enquote{Inferior} denote studies in which the authors attribute higher or lower performance to \glspl{llm} relative to humans, respectively. \enquote{Comparable} covers studies that report no substantial performance differences between \glspl{llm} and humans. \enquote{Inconsistent} is used when the classification within a study varies by task type or sub-aspect. An example is provided by \citeauthor{Shahriary2025} \cite{Shahriary2025}: while \glspl{llm} achieve better results than humans in sprint planning, they fall behind in risk management.

\begin{figure}[htbp]
\centering
\begin{tikzpicture}
  \begin{axis}[
    xbar,
    width=9cm, height=5cm,
    enlarge y limits=0.2,
    xmin=0,
    xlabel={Number of Studies},
    symbolic y coords={
      Not Recommended,
      Autonomous,
      Not Specified,
      Conditional,
      Human-in-the-Loop
    },
    ytick=data,
    yticklabel style={align=right},
    nodes near coords={
      \pgfmathfloattofixed{\pgfplotspointmeta}%
      \pgfmathtruncatemacro{\Count}{\pgfmathresult}%
      \pgfmathparse{100*\Count/45}%
      \Count\ (\pgfmathprintnumber[fixed,precision=0]{\pgfmathresult}\%)
    },
    nodes near coords align={horizontal},
    axis x line*=bottom,
    axis y line*=left,
    xmajorgrids=true,
    grid style={dotted, gray!50},
  ]
    \addplot[
      fill=customblue,
      draw=none
      ] coordinates {
      (2,Not Recommended)
      (2,Autonomous)
      (11,Not Specified)
      (11,Conditional)
      (19,Human-in-the-Loop)
    };
  \end{axis}
\end{tikzpicture}
\caption{Distribution of recommendation categories for the deployment of \glspl{llm} in the study corpus.}
\label{fig:study_recommendation}
\end{figure}
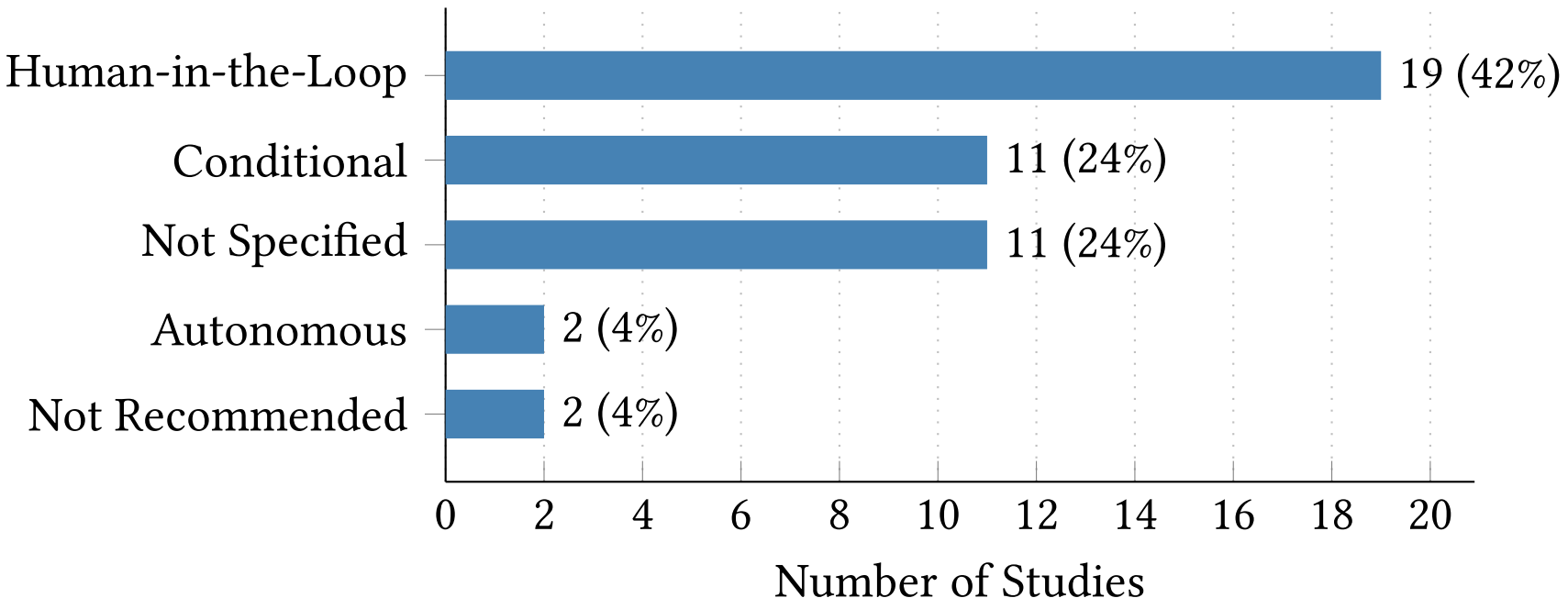

\paragraph{Recommendations from the Studies}
Recommendations were classified into five categories, whose distribution is shown in \autoref{fig:study_recommendation}. \enquote{Human-in-the-Loop} describes an approach in which \gls{llm} outputs were reviewed, revised, or approved by humans. \enquote{Autonomous} covers studies that advocate deployment without ongoing human oversight. \enquote{Conditional} is used when the recommendation is tied to prerequisites, such as specific task types, contextual conditions, or user groups. \enquote{Not Recommended} groups studies that explicitly advise against using \glspl{llm} in the investigated context. \enquote{Not Specified} denotes studies that do not make any recommendation.

\subsection{Additional Extracted Features}
\label{sec:additional_features}
Beyond the core aspects of the reference model, additional features were extracted from the full texts of the primary studies that further characterize reporting and traceability. The following subsections address explicit expectations, information on participants, \gls{llm} configuration and prompting, aspects of fairness and transparency, the availability of supplementary materials, and observed visualizations.

\subsubsection{Explicit Expectations}
We recorded whether primary studies formulate specific expectations regarding \gls{llm} performance prior to presenting their results. Both formal hypotheses and clearly stated assumptions in the text, e.g., in the introduction or study design, were considered explicit. In the study corpus, 12 studies (27\,\%) formulate such expectations, while 33 studies (73\,\%) do not include any pre-formulated expectations.

\subsubsection{Participants \& Demographic Data}
A methodologically sound comparison between \glspl{llm} and humans requires a clearly defined human comparison group, as the abilities and backgrounds of participants may vary \cite{Schneider2025}. The reference model therefore emphasizes that the human comparison group must be described in a comprehensible manner to enable the classification of results and cross-study comparison.

Against this background, the following analysis examines which groups of people the primary studies use as a human comparison basis and how detailed the reported demographic data are. Both participants and evaluators were considered.

In the study corpus, 33 of 45 studies (73\,\%) report a specific number of human participants, while 12 studies (27\,\%) provide no information on sample size. Among studies with reported sample sizes, the range extends from a single participant to 515 participants \cite{DeBari2024,Garaccione2025,Michelutti2024}, with a median of 20 participants (IQR 8--33).

\begin{figure}[htbp]
\centering
\begin{tikzpicture}
  \begin{axis}[
    xbar,
    width=9.5cm, height=5cm,
    enlarge y limits=0.2,
    xmin=0,
    xlabel={Number of Studies},
    symbolic y coords={
      Not Specified,
      Mixed,
      Experts,
      Students
    },
    ytick=data,
    yticklabel style={align=right},
    nodes near coords={
      \pgfmathfloattofixed{\pgfplotspointmeta}%
      \pgfmathtruncatemacro{\Count}{\pgfmathresult}%
      \pgfmathparse{100*\Count/45}%
      \Count\ (\pgfmathprintnumber[fixed,precision=0]{\pgfmathresult}\%)
    },
    nodes near coords align={horizontal},
    axis x line*=bottom,
    axis y line*=left,
    xmajorgrids=true,
    grid style={dotted, gray!50},
  ]
    \addplot[
      fill=customblue,
      draw=none
    ] coordinates {
      (9,Not Specified)
      (5,Mixed)
      (13,Experts)
      (18,Students)
    };
  \end{axis}
\end{tikzpicture}
\caption{Distribution of participant types reported by the primary studies in the study corpus. \enquote{Mixed} includes studies in which students and experts were jointly considered.}
\label{fig:study_participants}
\end{figure}
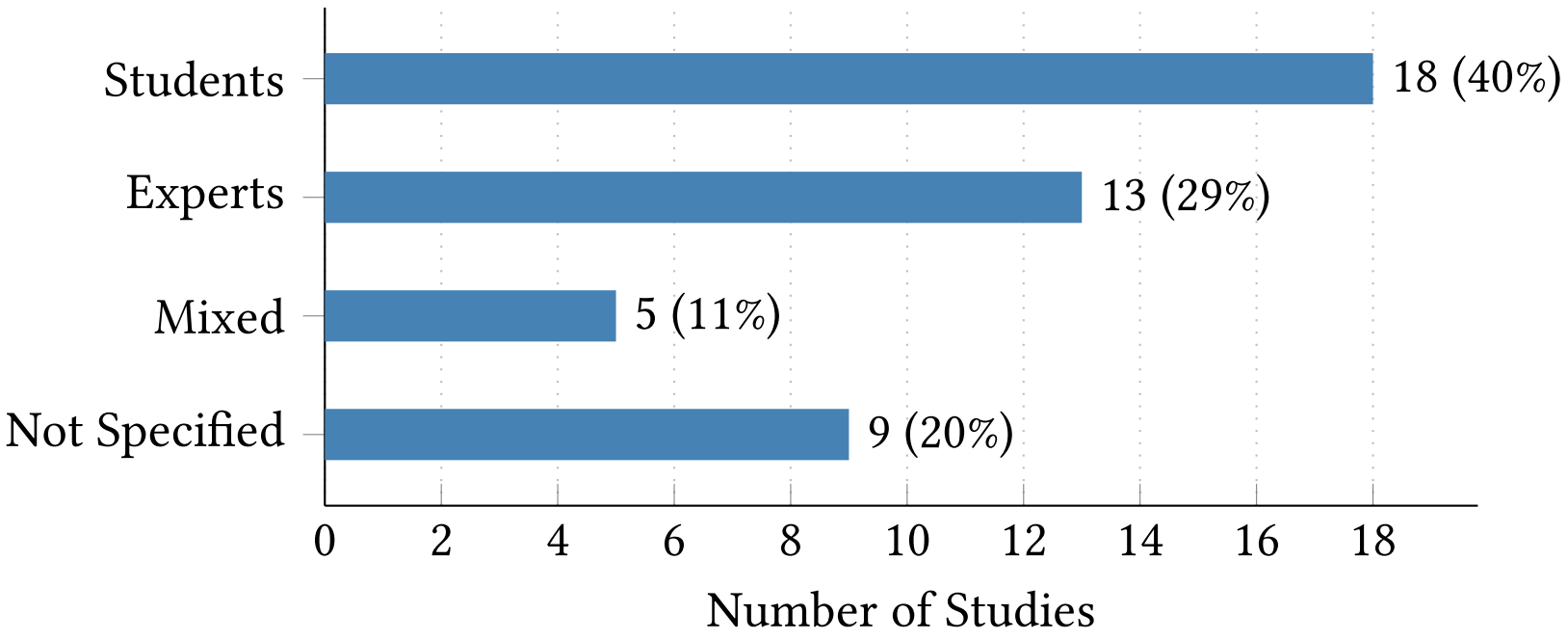

Regarding the composition of the human comparison groups, 18 studies examined students exclusively, while 13 studies included only experts. Five studies consider both groups jointly. In aggregate, students were thus examined in 23 studies and experts in 18 studies. In nine cases, no clear assignment is possible, typically due to missing demographic data or the absence of an explicit human sample. An overview of this classification is shown in \autoref{fig:study_participants}.

The level of detail in demographic reporting varies considerably across the study corpus. Some studies describe the human comparison group only generally as students or experts, or provide no information on the study population due to design constraints. Other studies characterize the sample more specifically, for instance through job title, professional experience, and industry or academic background for expert groups.

Students were more frequently described by their intended degree, such as Bachelor's or Master's (or undergraduate or graduate), sometimes supplemented by the course context. Gender distribution is reported in seven studies, age data in four studies. Excluded participants were explicitly documented in four studies.

\subsubsection{Prompting \& Inference Parameters}
We examined how primary studies document the prompting and inference parameters of the \glspl{llm}. Inference parameters refer to technical settings such as temperature, top-$p$, top-$k$, max tokens, or seed, which control the model's sampling behavior.

\begin{figure}[htbp]
\centering
\begin{tikzpicture}
  \begin{axis}[
    xbar,
    width=8cm, height=9cm,
    enlarge y limits=0.1,
    xmin=0,
    xlabel={Number of Studies},
    symbolic y coords={
      Implementation \& Infrastructure,
      {Prompts (not provided)},
      Prompt Refinement,
      Zero-Shot,
      Reasoning,
      Role Descriptions,
      Few-Shot,
      Subtasks,
      Context,
      Parameters,
      Template,
      {Prompts (provided)}
    },
    ytick=data,
    yticklabel style={align=right},
    nodes near coords={
      \pgfmathfloattofixed{\pgfplotspointmeta}%
      \pgfmathtruncatemacro{\Count}{\pgfmathresult}%
      \Count
    },
    nodes near coords align={horizontal},
    axis x line*=bottom,
    axis y line*=left,
    xmajorgrids=true,
    grid style={dotted, gray!50},
  ]
    \addplot[
      fill=customblue,
      draw=none
    ] coordinates {
      (2,Implementation \& Infrastructure)
      (3,{Prompts (not provided)})
      (3,Prompt Refinement)
      (5,Zero-Shot)
      (5,Reasoning)
      (5,Role Descriptions)
      (6,Few-Shot)
      (6,Subtasks)
      (9,Context)
      (10,Parameters)
      (13,Template)
      (42,{Prompts (provided)})
    };
  \end{axis}
\end{tikzpicture}
\caption{Reporting of prompting strategies and inference parameters across the study corpus. Multiple assignments per study were possible.}
\label{fig:llm_params_prompting}
\end{figure}
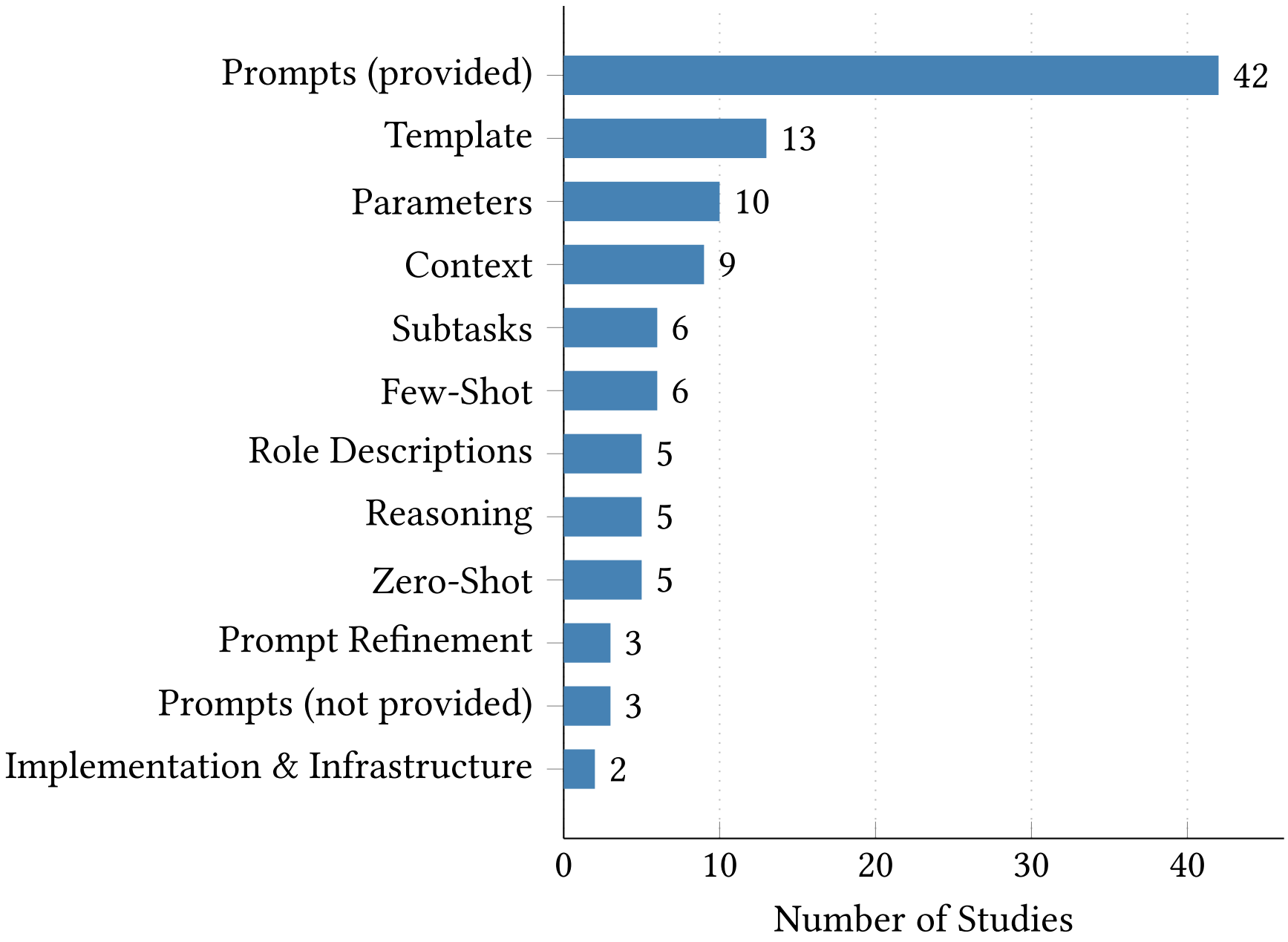

In 42 studies (93\,\%), the prompts used were available in the full text or through supplementary materials. Three studies mention the use of prompts without documenting or providing the specific prompt texts. An overview of the documented features is shown in \autoref{fig:llm_params_prompting}.

In terms of prompt design, several studies structure inputs using templates and augment them with additional context, such as task artifacts or accompanying information. Some studies shape the interaction through decomposition into subtasks or through role descriptions. In addition to reasoning strategies such as Chain-of-Thought, Zero-Shot and Few-Shot approaches were also employed. Iterative prompt refinement occurs only sporadically.

Technical configuration parameters were reported less consistently than prompt texts and were explicitly documented in only 10 studies (22\,\%). Details regarding implementation and infrastructure, such as the toolchain, execution environment, or API integration, were also rarely mentioned.

Overall, the documentation thus concentrates heavily on prompt design, while inference parameters and execution-environment details were reported less consistently.

\subsubsection{Fairness}
\label{sec:fairness}
We examined whether primary studies explicitly discuss fairness considerations in the comparison between \glspl{llm} and humans. Evidence is taken to mean explicitly named references in the full text, e.g., in the methodology section or in sections on threats to validity, that justify comparable task conditions, aids, or evaluation criteria. A substantive assessment of whether the study conditions were actually fair was not part of the extraction.

In the study corpus, 34 studies (76\,\%) explicitly address fairness between \glspl{llm} and humans, while 11 studies (24\,\%) do not document such discussions.

\subsubsection{Reproducibility \& Supplementary Materials}
Reproducibility of the primary studies is assessed based on whether the required information and materials were sufficiently documented. If prompts were described in a study, their availability is treated as a minimum requirement. If the prompts used were absent from both the full text and supplementary materials, the criterion is rated as not met.

In the study corpus, 41 studies (91\,\%) meet this criterion, while 4 studies (9\,\%) do not provide sufficient information or materials. Supplementary materials were provided by 27 studies (60\,\%). These were primarily published via GitHub\footnote{\url{https://github.com}} (14), Zenodo\footnote{\url{https://zenodo.org}} (8), and figshare\footnote{\url{https://figshare.com}} (4). Three studies use GitHub in addition to another platform \cite{Olmez2024,Paltenghi2024,Zheng2025}.

\subsubsection{Visualizations}
\label{sec:visualizations}
Of the 45 primary studies, 34 (76\,\%) include diagrams, while 11 (24\,\%) report results without visualizations. Bar and column charts were the most common visualization (19), followed by box plots (9). Visualizations that capture variability remain comparatively rare: violin plots appear in four studies, two of which examine only a single human participant \cite{DeBari2024,Garaccione2025}. Heatmaps, scatter plots, histograms, pie charts, and Venn diagrams each appear in three or fewer studies.

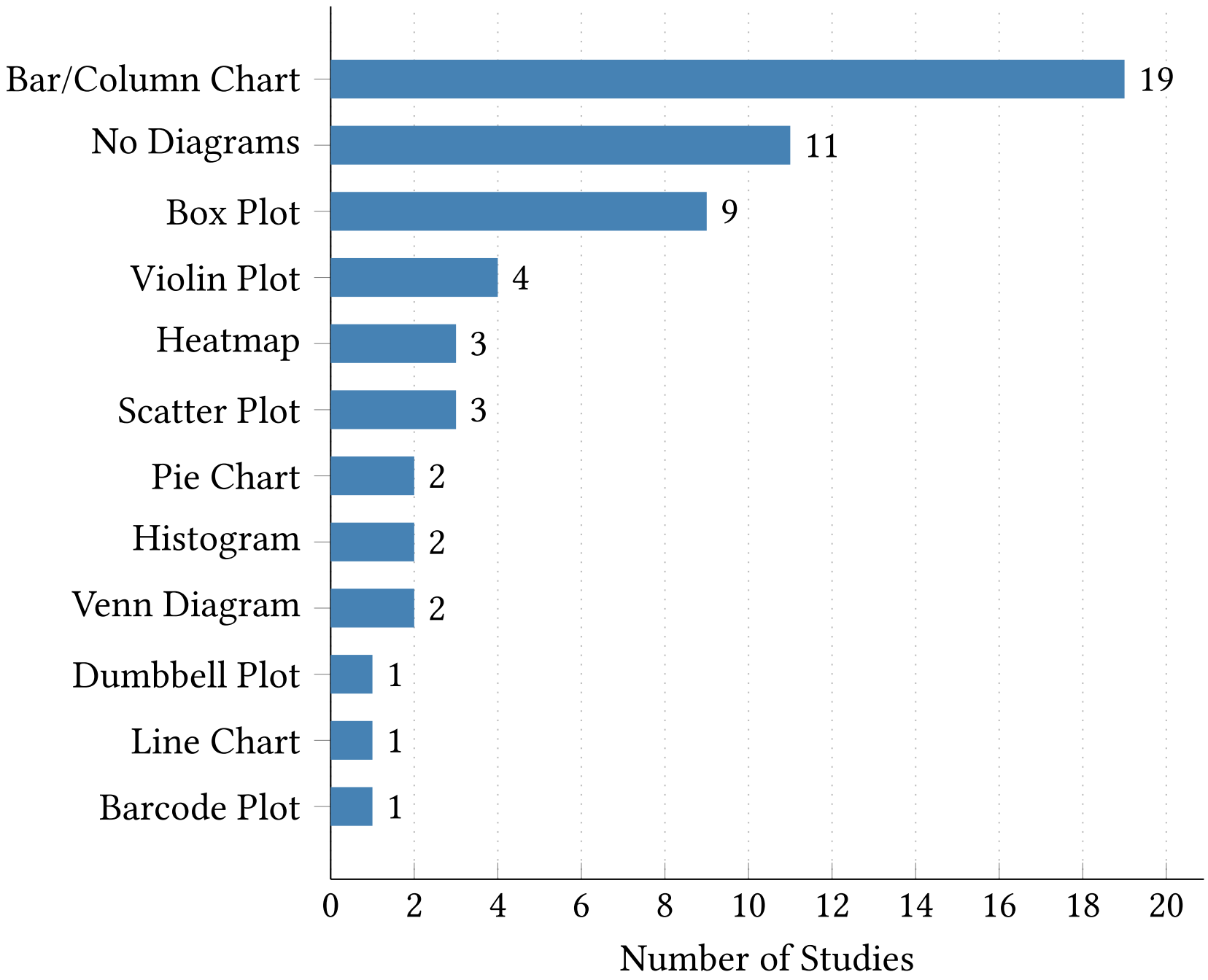
\begin{figure}[htb]
 \centering
 \begin{tikzpicture}
   \begin{axis}[
     xbar,
     width=9.5cm, height=9.5cm,
     enlarge y limits=0.1,
     xmin=0,
     xlabel={Number of Studies},
     symbolic y coords={
       Barcode Plot,
       Line Chart,
       Dumbbell Plot,
       Venn Diagram,
     Histogram,
       Pie Chart,
       Scatter Plot,
       Heatmap,
       Violin Plot,
       Box Plot,
       No Diagrams,
       Bar/Column Chart
     },
     ytick=data,
     yticklabel style={align=right},
     nodes near coords={
       \pgfmathfloattofixed{\pgfplotspointmeta}%
       \pgfmathtruncatemacro{\Count}{\pgfmathresult}%
       \Count
     },
     nodes near coords align={horizontal},
     axis x line*=bottom,
     axis y line*=left,
     xmajorgrids=true,
     grid style={dotted, gray!50},
   ]
     \addplot[
       fill=customblue,
       draw=none
     ] coordinates {
       (1,Barcode Plot)
       (1,Line Chart)
       (1,Dumbbell Plot)
       (2,Venn Diagram)
       (2,Histogram)
       (2,Pie Chart)
       (3,Scatter Plot)
       (3,Heatmap)
       (4,Violin Plot)
       (9,Box Plot)
       (11,No Diagrams)
       (19,Bar/Column Chart)
     };
   \end{axis}
 \end{tikzpicture}
 \caption{Use of diagram types across the study corpus to compare \glspl{llm} with humans. Studies without diagrams were recorded in the category \enquote{No Diagrams}. Multiple assignments per study were possible.}
 \label{fig:study_visualizations}
 \end{figure}

\section{Discussion}
\label{sec:discussion}
In the following, we answer our research questions, interpret our results, discuss threats to validity and future work. 

\subsection{Answers to Research Questions}
Based on our findings, we answer the research questions.

\begin{description}[leftmargin=0em, labelsep=0em]

\item \faQuestionCircle$\,$\textbf{RQ1: \textit{How were human--LLM comparisons designed with respect to task comparability and fairness?}}

The study corpus predominantly investigates direct comparisons between \glspl{llm} and humans, benchmark settings, augmentation scenarios, and tool evaluations, while studies explicitly aiming at human replacement were absent (cf.\ \autoref{fig:study_objectives}). 

Regarding task design, 60\,\% of the studies provide identical tasks to humans and \glspl{llm} (cf.\ \autoref{fig:study_tasks}). However, identical task descriptions alone do not guarantee fair comparisons, as humans often possess implicit contextual and domain knowledge that must be explicitly provided to \glspl{llm}~\cite{Schneider2025}. Moreover, the strong concentration on the GPT model family (93\,\%, cf.\ \autoref{sec:models_used}) limits the generalizability of findings across different \gls{llm} architectures.

Fairness considerations were explicitly discussed in 76\,\% of the studies (cf.\ \autoref{sec:fairness}). However, the depth of these discussions varies considerably, ranging from systematic consideration of comparable conditions to brief mentions. This variation indicates that fairness is frequently acknowledged but not consistently operationalized.\\

\item \faQuestionCircle$\,$\textbf{RQ2: \textit{Which methods were used to evaluate outputs produced by humans and LLMs, and how do they align with study objectives?}}

The evaluation of human and \gls{llm} outputs relies primarily on descriptive approaches, subjective ratings, and comparisons against reference solutions (cf.\ \autoref{fig:study_analysis}). For the direct comparison between humans and \glspl{llm}, descriptive comparisons were dominant, occurring in 89\,\% of studies (cf.\ \autoref{fig:bubble_methods}). In contrast, inferential statistical methods were less frequently applied, although they can provide stronger evidence for differences between human and \gls{llm} performance.

The choice of comparison methods varies across objectives. Augmentation studies apply a broader range of statistical approaches, including significance tests, effect sizes, and regression analyses, reflecting their goal of measuring changes caused by \gls{llm} support. Benchmark studies and tool evaluations, in contrast, rely predominantly on descriptive comparisons because they primarily assess performance against references or evaluate specific systems (cf.\ \autoref{fig:bubble_methods}).\\

\item \faQuestionCircle$\,$\textbf{RQ3: \textit{Which methodological gaps, ambiguities, and implicit assumptions emerge in human--LLM comparisons?}}

The analysis reveals several recurring methodological gaps. First, benchmark studies often rely on external human reference data, which limits the traceability of contextual factors such as participant characteristics, task conditions, and evaluation settings. Consequently, comparability between human and \gls{llm} results is sometimes difficult to assess.

Second, complex study designs expose ambiguities regarding the roles of humans and \glspl{llm}. In hybrid settings, such as \gls{hitl} approaches, \glspl{llm} may not simply represent a parallel comparison subject but rather become part of a combined workflow. Similarly, humans may take different roles as participants, evaluators, or intermediaries, which were not always explicitly distinguished.

Third, reporting practices reveal inconsistencies regarding reproducibility and transparency. While prompts were available in most studies (93\,\%), technical configurations such as inference parameters were reported much less frequently (22\,\%). This limits the ability to reproduce and interpret generated outputs.

Overall, the findings indicate that current human--\gls{llm} comparisons frequently rely on implicit assumptions about fairness, comparability, and evaluation validity. Making these assumptions explicit is essential for improving methodological rigor and enabling meaningful cross-study comparisons.

\end{description}

\subsection{Interpretation}
\label{sec:interpretation}
By applying the reference model by \citeauthor{Schneider2025} \cite{Schneider2025} to the study corpus, recurring decision processes and information flows become comparable across studies. This allows patterns in the study landscape during the investigation period to be identified. Beyond the marked increase in publications, particularly notable were the varying conventions in study design and reporting, for instance in the formulation of hypotheses and expectations, the documentation of framework conditions, and the use of statistical comparison methods. The following subsections contextualize these findings.

\subsubsection{Maturity of the Research Field}
\label{sec:research_maturity}
A central pattern is the discrepancy between reported performance and the derived deployment recommendations. While a substantial proportion of the studies classify the performance of \glspl{llm} as comparable or superior in certain aspects, recommendations for autonomous use remain rare, and deployment is predominantly recommended within a \gls{hitl} configuration or under specific conditions. This makes clear that the classification of relative performance does not automatically translate into a recommendation for autonomous use.

This observation suggests that performance metrics typically capture only a subset of practical suitability. Deployment recommendations frequently require the consideration of additional criteria that were not always quantitatively captured in the studies and that sometimes enter the conclusion only through argumentation. Consequently, it remains partially unclear which factors beyond measured performance shape the recommendation and why autonomous use is not endorsed despite good results.

This lack of operationalization also affects fairness assessments. Future studies should operationalize fairness by explicitly defining the contextual knowledge, environmental conditions, and interaction possibilities provided to humans and \glspl{llm}, enabling more transparent comparisons.

At the same time, the findings show that methodological conventions are not yet consistent across the corpus. Expectations or hypotheses were documented a priori in only a subset of the studies, and performance differences were frequently reported without inferential statistical testing or effect sizes. In terms of the maturation step addressed by \citeauthor{Schneider2025} \cite{Schneider2025}, this characterizes a field that rapidly produces evidence and is still establishing shared standards for robust comparison and reliable interpretation of results.

\subsubsection{Generalizability and Transparency}
In 42 of 45 studies, models from the GPT family were employed (cf.\ \autoref{fig:study_llm}), with most studies examining only a single model. The corpus thus reflects the focus of current research practice, yet the transferability to other \glspl{llm} and framework conditions remains limited. Comparisons with other proprietary or open-weight models were rare, leaving it unclear to what extent the findings can be generalized to other model families.

This concentration on proprietary models also raises long-term reproducibility concerns. Once a vendor retires a closed-weight model, researchers cannot run it independently. OpenAI, for instance, announced the retirement of GPT-4o from the ChatGPT interface in February 2026 \cite{OpenAI2026}, a model used by 11\,\% of the studies in our corpus (cf.\ \autoref{fig:study_llm}). While API access was not affected in this case, the example illustrates that studies relying on closed-weight models face reproducibility risks that open-weight alternatives would mitigate.

The transparency of \gls{llm} specifications is also inconsistent. While some studies report specific model names and technical details, others remain at the product-name level, such as ChatGPT (cf.\ \autoref{tab:llm_reporting_styles}). When the version designation is unclear, this can impede reproducibility and traceability. More generally, the reproducibility of human--LLM comparisons depends on whether the conditions under which outputs are generated are sufficiently documented. Without adequate information about the model configuration and other execution conditions, observed differences cannot be reliably attributed to model capabilities or study design choices. Comparability therefore depends not only on the model selected but also on the precision with which the technical baseline and generation conditions are described.

On a positive note, prompt texts were explicitly documented in 42 studies, suggesting that this practice is well established. Inference parameters, however, were explicitly reported in only 10 studies (cf.\ \autoref{fig:llm_params_prompting}). The corpus thus underscores, in the spirit of the reference model, the importance of consistently making assumptions and framework conditions explicit so that results can be transparently contextualized \cite{Schneider2025}.

\subsection{Methodology and Reporting}
The quality assessment across the study corpus is overall high, with 37 of 45 studies (82\,\%) achieving the highest normalized score. This may in part be attributable to the selection of peer-reviewed primary studies (inclusion criterion~I3, cf.\ \autoref{tab:inclusion_criteria}).

Nevertheless, two recurring patterns emerge for quality criteria Q5 and Q9 (cf.\ \autoref{tab:quality_criteria}): Q5 scores particularly low in studies without their own recruitment. This does not represent a methodological shortcoming in the strict sense but rather illustrates that standardized criteria catalogs cannot be applied without qualification to all study types and must therefore always be assessed in context. Q9, by contrast, reveals a substantively relevant gap, as potential biases were not adequately reflected in all studies.

Divergent priorities were also apparent in the presentation of results. Many studies present results using summary visualizations such as bar and column charts, while plots that capture variability such as box plots and violin plots appear less frequently (cf.\ \autoref{sec:visualizations}). As a result, it is not always visually apparent how strongly measured values vary and to what extent differences were driven by individual outliers or small sample sizes. Particularly in the context of probabilistic \gls{llm} outputs and heterogeneous human performance, making variability and uncertainty visible is beneficial for understanding and traceability.

\subsection{Applicability of the Reference Model}
\label{sec:applicability}
The application of the reference model shows that key characteristics of the studies in the corpus can be mapped largely consistently to the model's components. At the same time, it becomes apparent where the modeling reaches its limits, because relevant processes were not planned in the study design, were insufficiently documented, or cannot be unambiguously assigned to the model pathways in hybrid designs. The following subsections elaborate on these findings.

\subsubsection{Prompting as an Implicit Process}
Prompt texts were frequently documented in the study corpus (cf.\ \autoref{fig:llm_params_prompting}). However, typically only the final version of the prompt is reported, while its development and the prompting techniques employed often remain implicit.

The extraction reveals that many studies use prompting as a configurable instrument, for instance through templates, additional context, decomposition into subtasks, or role descriptions (cf.\ \autoref{fig:llm_params_prompting}). These elements indicate an upstream development process that enables and substantially shapes the actual task processing by the \gls{llm}. Prompt refinement, however, is documented in only 7\,\% of the studies in the corpus. It therefore frequently remains unclear to what extent prompting took place as an exploratory process, whether different variants were tested, and which criteria ultimately guided the choice of the final version.

Within the framework of the reference model, this means that a relevant portion of the actual information flow is not visible in practice as a distinct, traceable decision process. The reference model can account for the prompt texts used as manifestations of the task description, yet the methodologically central part of prompt development often remains hidden as an implicit preliminary step.

This creates an interpretive gap: differences in results cannot be attributed solely to the performance of the \glspl{llm} but were potentially also an expression of different prompting strategies that were not transparently presented in the study report.

\subsubsection{Limitations of the Model's Application}
The limitations of the model's application in the study corpus can be divided primarily into structural limitations and challenges posed by hybrid designs.

Structural limitations become apparent when specific model pathways were not traversed due to the study design. This is particularly evident in studies without their own recruitment, in which human performance is drawn from external reference data. In such cases, key decisions of the human pathway cannot be reconstructed from the primary study, because they lie outside the respective study design.

Complexity-related limitations arise when roles and responsibilities cannot be clearly delineated along the linear model pathways. In hybrid designs in which participants assume different functions, such as in \gls{hitl} approaches or \gls{llm}-as-a-Judge scenarios, linear modeling reaches its limits. Because the reference model guides actors along a single pathway, such role distributions and overlaps can only be inadequately represented. While the assignment remains technically possible, the semantic clarity is lost, and the model comparison becomes interpretation-dependent at this point.

The limitations described were not necessarily to be understood as weaknesses of the reference model but also as a consequence of its purpose and level of abstraction. \citeauthor{Schneider2025} explicitly emphasize that studies may and should vary in their design and understand the model primarily as inspiration and a checklist for planning and reporting, not as a rigid schema \cite{Schneider2025}.

Moreover, the underlying notation is deliberately kept simple to make information flows transparent without mapping every detail of a study design. Against this background, the central challenge lies less in completing the model than in maintaining a balance between comprehensibility, utility, and granularity, so that the model fulfills its orientation and diagnostic function without restricting the creativity and diversity of legitimate study designs \cite{Schneider2025}.

\subsection{Potential Improvements to the Reference Model}
\label{sec:model_improvements}
The following considerations were intended as suggestions for the further refinement of individual model components and aim to identify possible development paths for the reference model. The proposed refinements were marked in red.

\subsubsection{Incremental Refinements}
\paragraph{Prompts and Parameters}
The documentation practices observed in the corpus suggest that the reference model does not require fundamental restructuring but rather targeted refinement at a few specific points. A first incremental refinement models the input of the \gls{llm} pathway more explicitly by mapping prompts and configuration details to a dedicated artifact within the model. Since prompt texts were already documented in 93\,\% of the examined studies (cf.\ \autoref{fig:llm_params_prompting}), the inclusion of this artifact follows established reporting practice.

In terms of content, the artifact represents all relevant input information for the \gls{llm}. At its core, it captures the prompt text and the model designation used, as both pieces of information were conceptually present in every study and directly shape the generation of results, even when they were not always reported precisely.

Inference parameters and other technical details can be included as optional extensions, provided they were available in the respective setting or were reported in the study. This accounts for the fact that not all providers disclose such parameters. In this way, the artifact bundles the information critical to reproducibility and comparability into a single explicit element without overloading the graphical notation.

\begin{figure}[!ht]
\includegraphics[width=\textwidth]{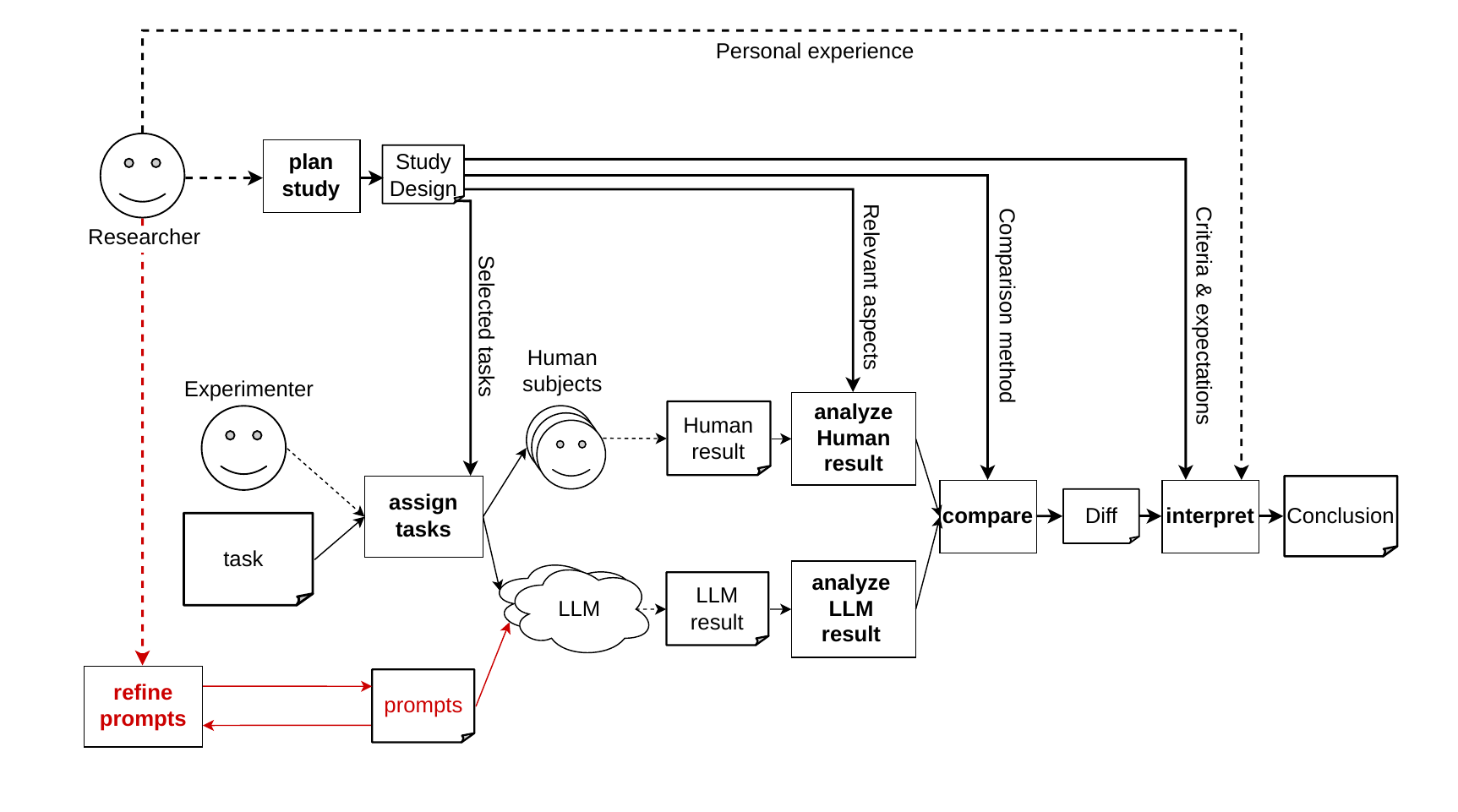}
\caption{Refined reference model incorporating both incremental refinements: an explicit \enquote{Prompts} artifact as input to the \gls{llm} pathway, and a feedback loop for iterative prompt refinement. The artifact represents the prompt text and the model identifier used. Inference parameters and additional \gls{llm} specifications can optionally be included (based on \cite{Schneider2025,Stapel2014}).}
\label{fig:reference_flow_refined}
\end{figure}

\paragraph{Iterative Prompting}
The prompting techniques frequently observed in the corpus further suggest that the final input does not necessarily originate as a one-time draft, while details about prompt refinement were explicitly provided in only three studies (cf.\ \autoref{fig:llm_params_prompting}). A second incremental refinement therefore complements the Prompts artifact with a feedback loop that captures the iterative development of prompts. \autoref{fig:reference_flow_refined} shows the refined reference model that integrates both refinements.

The extent to which and by which criteria such iterations actually occur should be investigated in detail in future work and substantiated through appropriate empirical evidence.

% TODO: reference-model-flow-incr1.pdf ggf. löschen, da nicht mehr benötigt

\subsubsection{Model Variant for Benchmarks}
As \autoref{fig:study_objectives} shows, 27\,\% of the studies in the corpus were classified as benchmark studies. In these studies, no separate human sample is collected; instead, the human comparison basis is drawn from existing reference data, such as gold standards or ground truths.

This leaves a central process step of the reference model structurally unaccounted for. The human information flow specified in the model is not anchored in the study design of benchmark studies but is replaced by a reference generated outside the primary study. Without explicit modeling of this data source, contextual information about the origin and creation of the reference frequently remains invisible in the study report. In particular, it is then not reliably traceable under which task and framework conditions the reference data were collected and to what extent these conditions were comparable to the \gls{llm} setting.

\begin{figure}[!ht]
\includegraphics[width=\textwidth]{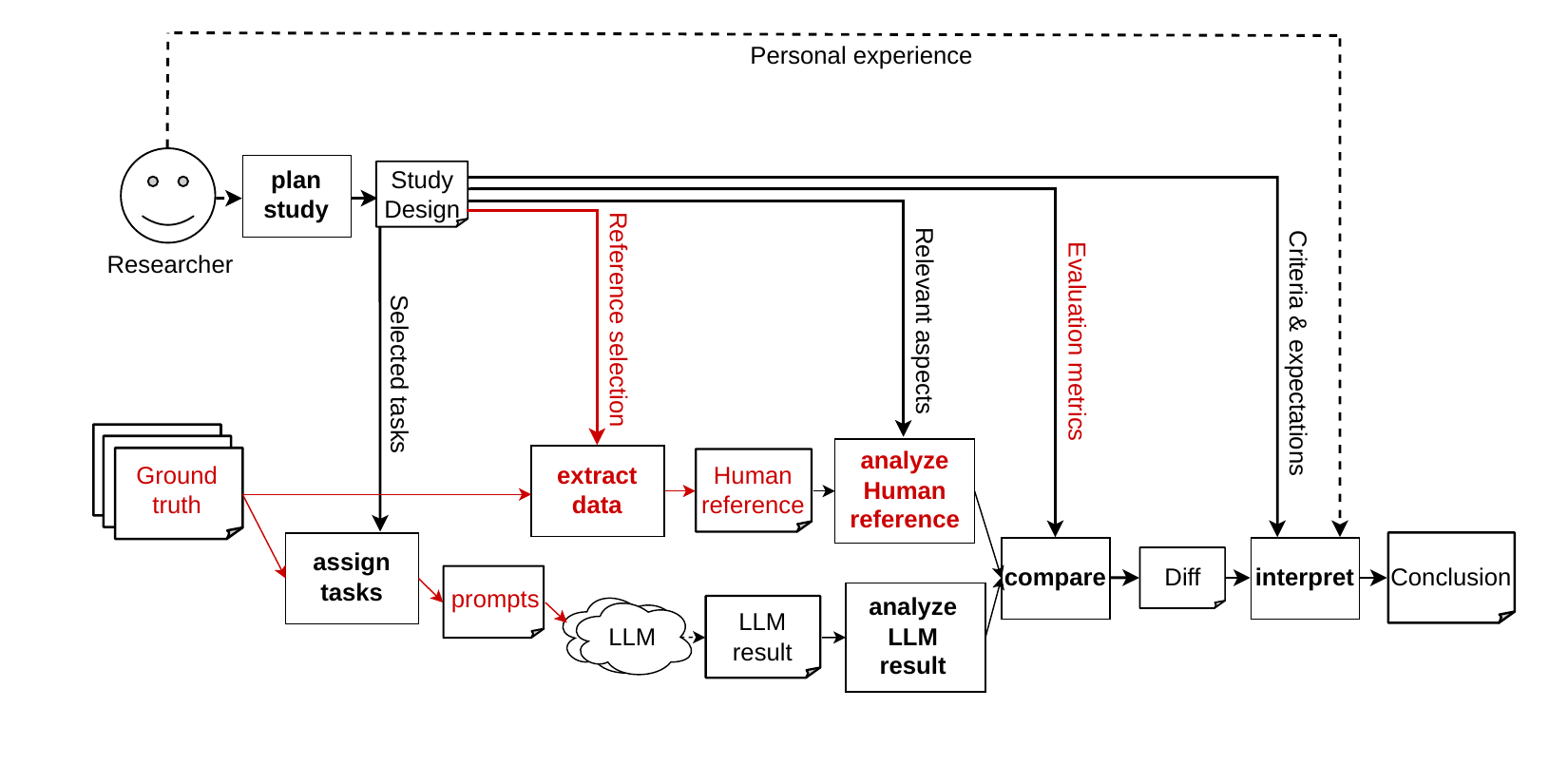}
\caption{Proposal for a model variant of the reference model for benchmark studies. External reference data were integrated into the reference model via an explicit \enquote{Ground Truth} artifact (based on \cite{Schneider2025,Stapel2014}).}
\label{fig:reference_flow_benchmark}
\end{figure}

\paragraph{Explanation of the Model Variant}
The model variant proposed in \autoref{fig:reference_flow_benchmark} addresses this issue by introducing an explicit reference data pathway and anchoring external reference data as an independent artifact within the information flow. The human comparison basis is thus no longer treated as an implicit substitute for a human pathway traversed within the study, but is designated as an input \enquote{Ground Truth} that is particularly crucial for evaluation and comparison.

In the study design, it is first specified which references were used (\enquote{Reference Selection}), for instance through the definition of a dataset split, search and filter criteria, or the selection of relevant labels. The subsequent activity \enquote{extract data} describes the selection and extraction of the required reference data as well as their transformation into a comparable representation. This step specifies which units will later enter the analysis as \enquote{Human reference}, including any normalizations or mappings. The activity \enquote{analyze Human reference} then prepares the reference data with respect to the \enquote{Relevant aspects} defined in the study design, for example through validation of the reference, derivation of comparison units per task, or aggregation rules for downstream analyses.

In parallel, the \gls{llm} pathway is captured as an explicit input via the \enquote{Prompts} artifact. The benchmark variant additionally makes visible that task instances from the Ground Truth or task descriptions derived from it can feed into prompt creation. The comparison ultimately takes place through selected \enquote{Evaluation metrics}. This designation highlights that benchmark comparisons were typically implemented as metric-based evaluations and thus set different documentation priorities than comparative studies with independently collected human performance data.

\paragraph{Context Inheritance and Accountability}
The conceptual core of the benchmark variant is context inheritance. When a primary study uses external reference data as its human comparison basis, it assumes a transitive documentation responsibility for the comparison context. This responsibility can be made concrete at the Ground Truth artifact. The primary study should either report the relevant context itself (e.g., task description, data collection conditions, study population) or reference it with sufficient precision so that the origin and collection conditions of the reference remain traceable. Otherwise, it remains unclear whether observed differences were attributable to model performance or to contextual differences in the reference.

The specialization of the reference model not only makes this dependency visible but also locates it within the information flow. Missing contextual information thus appears not as a diffuse reporting gap but as a specifically identifiable deficit in the reference artifact and its transformation steps.

A distinction must be drawn between benchmark users, who use external reference data, and test-suite creators, who collect and provide reference datasets. When test-suite creators collect reference data through their own recruitment, the reference model can be applied in its original form to this creation process. Context inheritance then carries over from the test suite to the benchmark study that uses it.

Benchmark users typically cannot reconstruct the conditions under which the reference was created retrospectively; however, they must disclose the available contextual basis, clearly document the reference, and transparently communicate any remaining uncertainties regarding comparability.

Given the high number of benchmark studies in the corpus (cf.\ \autoref{fig:study_objectives}), the model variant thus accommodates a common study type and strengthens the diagnostic and comparative function of the reference model for a specific setting in which the human pathway lies structurally outside the primary study.

\subsubsection{Artifact: Checklist in Table Format}
\autoref{tab:checklist} summarizes the minimum information derived from the reference model and the extraction scheme as a compact checklist in table format for the planning and explicit reporting of comparative studies between \glspl{llm} and humans.

\begin{table}[ht]
\caption{Checklist based on a fictional example}
\label{tab:checklist}
\centering
\begin{tabular}{p{0.40\linewidth} p{0.53\linewidth}}
\toprule
Name & Description (Example) \\
\midrule
Objective & The aim of the study is\ldots\\
LLM Model Designation & GPT-3.5 (gpt-3.5-turbo-0613) \\
Tasks (LLM) & Completion of 5 tasks involving the creation of UML class diagrams \\
Tasks (Human) & Identical tasks, context: within the framework of a workshop \\
Analysis & Experts evaluate use-case descriptions based on 7 defined criteria \\
Comparison Method & Descriptive (average of criteria met) \\
Interpretation & Inconsistent, high-quality solutions for simple tasks, no solution for complex tasks \\
Number of Study Participants & 15 (5f, 5m, 5d) \\
Demographics & Students \\
LLM Configuration & Prompts, Seed 2391, Temperature 0, Template, One-Shot, Few-Shot \\
Expectations Stated? & Hypotheses H1--H4 formulated \\
Fairness Addressed? & Human participants were brought to the same knowledge level; \gls{llm} received additional UML context \\
Reproducibility Ensured? & Analysis, results, questionnaires, and prompts uploaded to Zenodo \\
\bottomrule
\end{tabular}
\end{table}

\subsection{Implications}
\label{sec:implications}
The results suggest that while the methodological quality of the included studies is overall high, recurring gaps exist in the documentation and validation of core methodological elements, such as hypotheses and expectations, inferential statistics, or the reflection of potential biases (cf.\ Q9 in \autoref{tab:quality_criteria}).

The quality criteria by \citeauthor{Dyba2008} and \citeauthor{Kitchenham2007} \cite{Dyba2008,Kitchenham2007} used in this study were general in nature and were typically used for ex-post classification in systematic literature reviews. The reference model by \citeauthor{Schneider2025} \cite{Schneider2025}, by contrast, is explicitly tailored to the comparison between \glspl{llm} and humans and specifies key context-specific decision and information flows that were particularly relevant for fairness, comparability, and reproducibility in this setting. Against this background, the reference model can be understood both as an analytical instrument and as a guide.

Accordingly, typical gaps can be identified early along the model components and targeted for avoidance. This includes in particular formalizing the comparison conditions between \glspl{llm} and humans as a design decision: What contextual information do humans receive implicitly, what must be made explicit for the \glspl{llm}, and how is this equivalence justified \cite{Schneider2025}? Likewise, it should be determined early which \enquote{Relevant aspects} were actually measured and whether the chosen metrics can support subsequent conclusions, particularly when concrete deployment recommendations were to be derived from performance findings (cf.\ \autoref{sec:research_maturity}).

A further important potential lies in the operationalization of the \gls{llm} pathway as a reproducible experimental setup. The study corpus shows that prompts were frequently available, while inference parameters and technical framework conditions were reported considerably less often (cf.\ \autoref{fig:llm_params_prompting}). For practical implementation, this means treating the \gls{llm} input as a verifiable artifact comprising prompts, model designations, and optionally technical parameters, in order to systematically capture key factors influencing \gls{llm} output and report them in a traceable manner.

Finally, the reference model supports the deliberate selection of appropriate comparison and analysis methods. Given the descriptive comparisons frequently observed in the corpus (cf.\ \autoref{fig:study_comparison_method}), the model can serve as a basis for assessing, already during study design, whether inferential statistical methods and effect sizes would be appropriate to robustly validate claims \cite{Schneider2025}. This orientation along the model does not conflict with the diversity of legitimate study designs: it makes visible which decisions were critical for subsequent interpretation and which minimum information is necessary so that results can be comprehensibly contextualized across studies.

\subsection{Threats to Validity}
\label{sec:threats}
The research presented in this paper is subject to some limitations and threats to validity, which we discuss using the classification by \citeauthor{Wohlin2012}~\cite{Wohlin2012}.

\subsubsection{Construct Validity}
The extraction along the dimensions of the reference model and supplementary features, such as fairness as a binary category, is subject to interpretation, because primary studies sometimes report methodological details implicitly and use inconsistent terminology. To safeguard the extraction scheme, it was first tested and then iteratively refined during the study.

Binary codings were supplemented by qualitative notes to document borderline cases in a traceable manner.

\subsubsection{Internal Validity}
To avoid premature exclusions, a conservative screening approach was adopted: uncertain cases were consistently carried forward from title \& abstract screening to the next stage. Decisions in the full-text screening were supported by direct comparison with the formalized inclusion and exclusion criteria (cf.\ \autoref{tab:inclusion_criteria} and \autoref{tab:exclusion_criteria}) and documented in a traceable manner.

All decisions were reviewed by at least one second author. Inconsistencies in the application of the criteria were discussed and resolved jointly. To further assess reliability, a test–retest procedure was conducted~\cite{Kitchenham2007}. A re-evaluation of 35 entries (30 randomly selected, 5 stratified from the final corpus) resulted in complete agreement with the original decisions.

\subsubsection{External Validity}
A key question is to what extent the derived patterns represent the state of the art in the field under consideration. A risk lies in incomplete coverage of relevant publications, as no forward or backward snowballing was conducted. To mitigate this, a broad search strategy across four established digital libraries (Scopus, IEEE Xplore, ACM Digital Library, SpringerLink) was employed and the search string was iteratively refined (cf.\ \autoref{sec:database_search}). Nevertheless, it cannot be ruled out that studies were not captured due to differing terminology, variations in database coverage, or indexing delays. Furthermore, publication bias cannot be excluded: studies with negative or non-significant differences may appear less frequently or be harder to locate, which could distort frequency patterns in the corpus.

In addition, the deliberately set inclusion and exclusion criteria (cf.\ \autoref{tab:inclusion_criteria}) limit generalizability. The restriction to peer-reviewed publications (I3) and English-language works (I5) strengthens the methodological floor but may exclude recent insights from gray literature or preprints. The substantive reach is further constrained by the focus on software engineering (I2) and the defined investigation period. Finally, the transferability of findings to other model families is limited, as the corpus is strongly dominated by the GPT family (cf.\ \autoref{fig:study_llm}).

\subsubsection{Conclusion Validity}
The analysis is primarily descriptive in nature and aims to characterize reporting practices and the application of the reference model. A quantitative aggregation of effects was neither possible nor intended due to the heterogeneity of study designs, tasks, and measures. Accordingly, no causal claims about the general superiority of \glspl{llm} can be derived from this study.

A remaining risk is that individual misclassifications or uncaptured studies may influence frequency patterns in marginal areas. To avoid overinterpretation, findings were therefore reported as patterns within the present corpus and claims supported by only a few studies were explicitly contextualized.

\subsection{Future Work}
Building on the results of this study, several starting points for future research emerge. First, the application of the reference model should be extended beyond the scope considered here. Cross-domain comparative studies were particularly suitable for examining whether the observed patterns (e.g., model families, inconsistent reporting depth) occur across domains or were highly context-dependent. Additionally, the controlled inclusion of gray literature can reveal which reporting practices were used outside the peer-review context and whether systematically different transparency or methodological profiles emerge.

A second direction concerns the discrepancy visible in the corpus between reported performance and derived deployment recommendations. The reference model structurally distinguishes between interpretation and conclusion and, through the pathway of \textit{Personal experience}, anticipates the influence of implicit factors \cite{Schneider2025}. The analysis of the study corpus points to the relevance of this dimension: demonstrated performance superiority does not automatically lead to a recommendation for autonomous use of \glspl{llm} but predominantly occurs within the framework of hybrid approaches. Which specific criteria underlie this restraint in detail cannot be derived from the data collected in this study. Qualitative analyses of the conclusion and threats-to-validity sections offer a promising approach to identify the implicit criteria that limit recommendations despite good performance findings (e.g., risk assessments, need for oversight, ethical concerns). Building on this, coded criteria catalogs could be developed to align comparative studies more closely with practice-relevant decision thresholds.

Finally, the proposed refinements and the benchmark variant should be evaluated in case studies to empirically validate their utility as a planning and reporting checklist and to derive pragmatic reporting recommendations.

\section{Conclusion}
\label{sec:conclusion}
The goal of this study was to examine the methodological quality and comparability of empirical studies that compare \glspl{llm} with human performance. To this end, the reference model by \citeauthor{Schneider2025} was applied to a corpus of 45 primary studies and proved to be an effective instrument for identifying documentation gaps.

Four digital libraries were searched using an iteratively refined search string, and the results were subjected to a multi-stage screening process. In addition to the analysis of the 45 peer-reviewed primary studies, a quality assessment and structured data extraction were conducted, capturing not only the core aspects of the reference model but also additional features such as prompting, reproducibility, fairness, and visualizations.

The results reveal a dynamic but methodologically heterogeneous field: although tasks were often declared as identical, the rationale for fairness varies. The study landscape is heavily concentrated on the GPT model family and is methodologically dominated by descriptive comparisons. Prompt texts were usually available, but their development and inference parameters frequently remain undocumented.

Limitations of the reference model become apparent in benchmark studies without recruitment as well as in hybrid and complex study designs. From these observations, two incremental refinements were derived: an explicit Prompts artifact and a feedback loop for iterative prompt refinement. A dedicated model variant extends the reference model to benchmark studies, where human reference data were inherited from external sources rather than collected within the study. Limitations of this study result from, the omission of snowballing, and the restriction to software engineering and peer-reviewed publications.

\section*{Data Availability}
\label{sec:supplementary_materials}
% TODO: Supplementary Materials als BibTeX-Referenz mit DOI zitieren? Titel: "Replication Package for 'Critical Application of a Reference Model for Studies on LLMs and Humans'"
The complete dataset of our study is available on Zenodo~\cite{herrmann2026_LLM_zenodo}:

\section*{Acknowledgements}
This paper is based on Çakır's master thesis~\cite{cakir2026ma} entitled ``Critical Application of a Reference Model for Studies on LLMs and Humans''.

%\balance
% \bibliographystyle{ACM-Reference-Format}
% \bibliography{references}

% TODO: Split Bibliography
\printbibliography[
  notkeyword=primary,
  title={References},
  resetnumbers=true,
]

\newrefcontext[labelprefix=S]
\printbibliography[
  keyword=primary,
  title={Primary Studies},
  resetnumbers=true,
]

\end{document}